%% file: main.tex
\documentclass[
reprint,
superscriptaddress,
amsmath,
amssymb,
aps,
prb,
floatfix]{revtex4-2}

\usepackage{graphicx}
\usepackage{dcolumn}
\usepackage{bm}
\usepackage[dvipsnames]{xcolor}
\usepackage{float}
\usepackage{verbatim}
\usepackage{xspace}
\usepackage{siunitx}
\usepackage[version=4]{mhchem}
\usepackage{enumitem}
\usepackage{multirow}
\usepackage[colorlinks=true,linkcolor=NavyBlue,citecolor=NavyBlue, urlcolor=gray]{hyperref}

\graphicspath{{./}}

\newcommand{\model}[0]{CarNet-M\xspace}

\newcommand*{\fref}[1]{Fig.~\ref{#1}}
\newcommand*{\tref}[1]{Table~\ref{#1}}
\newcommand*{\eref}[1]{Eq.~\eqref{#1}}

\newcommand{\manuscripttitle}{Magnetic Interatomic Potentials with Equivariant Cartesian Tensor Networks}
\begin{document}

\title{\manuscripttitle}

\author{Mingxiang Zhang}
\thanks{These authors contributed equally to this work.}
\affiliation{Institute of Fundamental and Frontier Sciences, University of Electronic Science and Technology of China, Chengdu, China}
\author{Yang Zhou}
\thanks{These authors contributed equally to this work.}
\affiliation{National Engineering Research Center of Electromagnetic Radiation Control Materials, University of Electronic Science and Technology of China, Chengdu, China}
\affiliation{Key Laboratory of Multi Spectral Absorbing Materials and Structures of Ministry of Education, University of Electronic Science and Technology of China, Chengdu, China}
\author{Qun Chen}
\affiliation{Institute of Fundamental and Frontier Sciences, University of Electronic Science and Technology of China, Chengdu, China}
\author{Longjiang Deng}
\affiliation{National Engineering Research Center of Electromagnetic Radiation Control Materials, University of Electronic Science and Technology of China, Chengdu, China}
\affiliation{Key Laboratory of Multi Spectral Absorbing Materials and Structures of Ministry of Education, University of Electronic Science and Technology of China, Chengdu, China}
\author{Mingjian Wen}
\email{mjwen@uestc.edu.cn}
\affiliation{Institute of Fundamental and Frontier Sciences, University of Electronic Science and Technology of China, Chengdu, China}

\begin{abstract}

    The properties of magnetic materials are intimately linked to the interplay between atomic structure and magnetic order.
    Capturing this interplay in atomistic simulations remains challenging owing to the complexity of magnetic interactions and their dependence on the local atomic environment.
    Here we introduce \model{}, a machine learning interatomic potential for both magnetic and nonmagnetic systems.
    The model represents atomic environments and local magnetic moments using irreducible Cartesian tensors, respecting spatial and time-reversal symmetries.
    When all magnetic moments vanish, it naturally reduces to its nonmagnetic counterpart, enabling pretraining without magnetic moment labels.
    \model{} accurately predicts energies, atomic and magnetic forces, and stresses across diverse magnetic materials, outperforming existing magnetic potentials on \ce{FeAl}, \ce{CrN}, and \ce{FePd} benchmarks.
    In iron, it captures the influence of atomic motion on the Curie temperature and, with targeted refinement, the pressure-induced bcc--hcp magnetostructural transition.
    Remarkably, pretraining on MatPES without magnetic moment labels recovers much of the benefit of explicit magnetic pretraining when finetuning on iron, even for predicting energy differences between magnetic states at fixed atomic geometry.
    These findings open a route to developing magnetic interatomic potentials by leveraging existing large-scale atomistic datasets.

\end{abstract}


\maketitle

\section{Introduction}

The properties of magnetic materials depend strongly on the interplay between atomic structure and magnetic order.
Understanding this interplay is essential for a wide range of applications, including the design of structural alloys~\cite{vitos2006evidence}, the development of high-performance permanent magnets~\cite{coey2011hard}, and magnetic information storage~\cite{chappert2007emergence}.
In Fe, for example, the pressure-induced structural transition is accompanied by a loss of ferromagnetism~\cite{mathon2004dynamics,dupe2013mechanism}.
Predicting the behavior of magnetic materials at the atomic level therefore requires describing how magnetic order influences interatomic interactions and how changes in atomic structure, in turn, affect magnetism.

Spin-polarized density functional theory (DFT)~\cite{kohn1965self,vonbarth1972local} provides a first-principles description of this coupling, but its computational cost limits the system sizes and time scales accessible to direct simulation.
A computationally less demanding alternative is to assign a local magnetic moment to each atom and describe the interactions between moments using a spin Hamiltonian~\cite{skubic2008method,eriksson2017atomistic}.
In the classical Heisenberg model~\cite{heisenberg1928zur}, for example, magnetic moments of fixed magnitude interact through pairwise exchange.
Allowing the exchange interactions to depend on interatomic distances couples the magnetic and atomic degrees of freedom~\cite{ma2008large}.
Constructing suitable analytical expressions for these interactions, however, becomes increasingly challenging when local moments vary in both magnitude and orientation and their interactions depend on the surrounding atomic environment.

Machine learning interatomic potentials (MLIPs) offer a flexible alternative by learning these interactions directly from electronic-structure calculations~\cite{unke2021machine,musil2021physics}.
Conventional MLIPs, however, depend only on atomic structure and therefore cannot distinguish magnetic states at fixed geometry.
A central challenge is how to represent the local atomic and magnetic environments jointly.
Building on conventional spin models, SNAP coupled with a Heisenberg Hamiltonian~\cite{nikolov2021data} and SpinGNN~\cite{yu2024spin} combine machine learning with explicit descriptions of magnetic interactions.
More general spin--lattice interactions can be learned through joint structural and magnetic descriptors, as in spin-dependent symmetry functions~\cite{eckhoff2021high}, mMTP~\cite{novikov2022magnetic}, magnetic ACE~\cite{drautz2020atomic,rinaldi2024non}, DeepSPIN~\cite{yang2024deep}, and NEP-Spin~\cite{chen2026nep}.
More recently, message-passing neural networks such as MagNet~\cite{yuan2024equivariant}, SpinGNN++~\cite{yu2024physics}, mMACE~\cite{ho2026equivariant}, HotPP-Spin~\cite{wang2026cartesian}, and MagPT~\cite{shi2026atomistic} have enabled the iterative learning of coupled structural and magnetic representations.
Beyond describing interactions between finite magnetic moments, magnetic MLIPs must also accommodate atoms with vanishing magnetic moments, for which the moment direction is undefined.
This raises the question of how the structural representations underlying magnetic and nonmagnetic MLIPs can be shared within a unified architecture.

A related question is how to obtain sufficiently diverse magnetic training data.
Pretraining on large, chemically diverse datasets has transformed the development of conventional MLIPs.
Foundation models such as M3GNet~\cite{chen2022universal}, CHGNet~\cite{deng2023chgnet}, GPTFF~\cite{xie2024gptff}, MACE-MP-0~\cite{batatia2025foundation}, and GRACE~\cite{lysogorskiy2026graph} enable atomistic simulations across a wide range of materials, either directly or after finetuning on relatively small material-specific datasets.
Extending this pretraining paradigm to magnetic MLIPs, however, requires sampling both structural and magnetic degrees of freedom.
Each atomic structure can support numerous magnetic configurations differing in the magnitudes and orientations of local moments, greatly expanding the configuration space.
Recent developments in constrained DFT, including DeltaSpin~\cite{cai2023self} and first-principles spin--lattice dynamics~\cite{zhang2026fully}, have facilitated the exploration of this configuration space.
Despite these advances, generating large-scale magnetic datasets remains a formidable computational challenge.
Existing datasets for conventional MLIPs~\cite{barrosoluque2024open,kaplan2025foundational,cavignac2026ai} already cover diverse chemical and structural environments, even when consistent magnetic moment labels are unavailable.
Can we leverage these datasets to pretrain magnetic MLIPs without magnetic moment labels, and if so, how much of the benefit of pretraining with explicit magnetic moments can we recover?

To address these questions, we introduce \model{}, a magnetic interatomic potential based on equivariant Cartesian tensor networks.
\model{} couples irreducible Cartesian tensors~\cite{chen2025atomistic,wen2026reusable} constructed from relative atomic positions and local magnetic moment vectors while respecting spatial and time-reversal symmetries.
This construction has three important consequences.
First, retaining both the magnitude and orientation of each moment allows \model{} to describe collinear and noncollinear magnetic states.
Second, as a moment approaches zero, the tensors encoding its orientation vanish continuously, so no arbitrary choice of direction is needed at a nonmagnetic site.
Third, when all magnetic moments are set to zero, \model{} reduces exactly to the nonmagnetic CarNet architecture~\cite{chen2025atomistic}.
This last property enables \model{} to be pretrained on large atomistic datasets with or without magnetic moment labels and subsequently finetuned on smaller magnetic datasets.

\model{} accurately predicts energies, atomic and magnetic forces, and stresses across diverse magnetic materials.
On the \ce{FeAl}, \ce{CrN}, and \ce{FePd} benchmarks, it substantially outperforms existing magnetic potentials such as mMTP and mMACE.
Beyond these benchmarks, we find that thermal displacements weaken ferromagnetic order in bcc Fe, lowering the predicted Curie temperature.
We further demonstrate how errors in the relative stability of competing magnetic states can guide targeted refinement of the potential for the pressure-induced bcc--hcp transformation.
Finally, exploiting the nonmagnetic limit of \model{} enables pretraining on MatPES~\cite{kaplan2025foundational} without magnetic moment labels, greatly reducing the amount of magnetic data needed for finetuning on Fe.
This strategy recovers much of the benefit of pretraining with explicit magnetic moments.

\section{Results}
\label{sec:results}

\subsection{Modeling magnetic systems}
\label{sec:model}

\begin{figure*}[!t]
    \centering
    \includegraphics[width=0.95\textwidth]{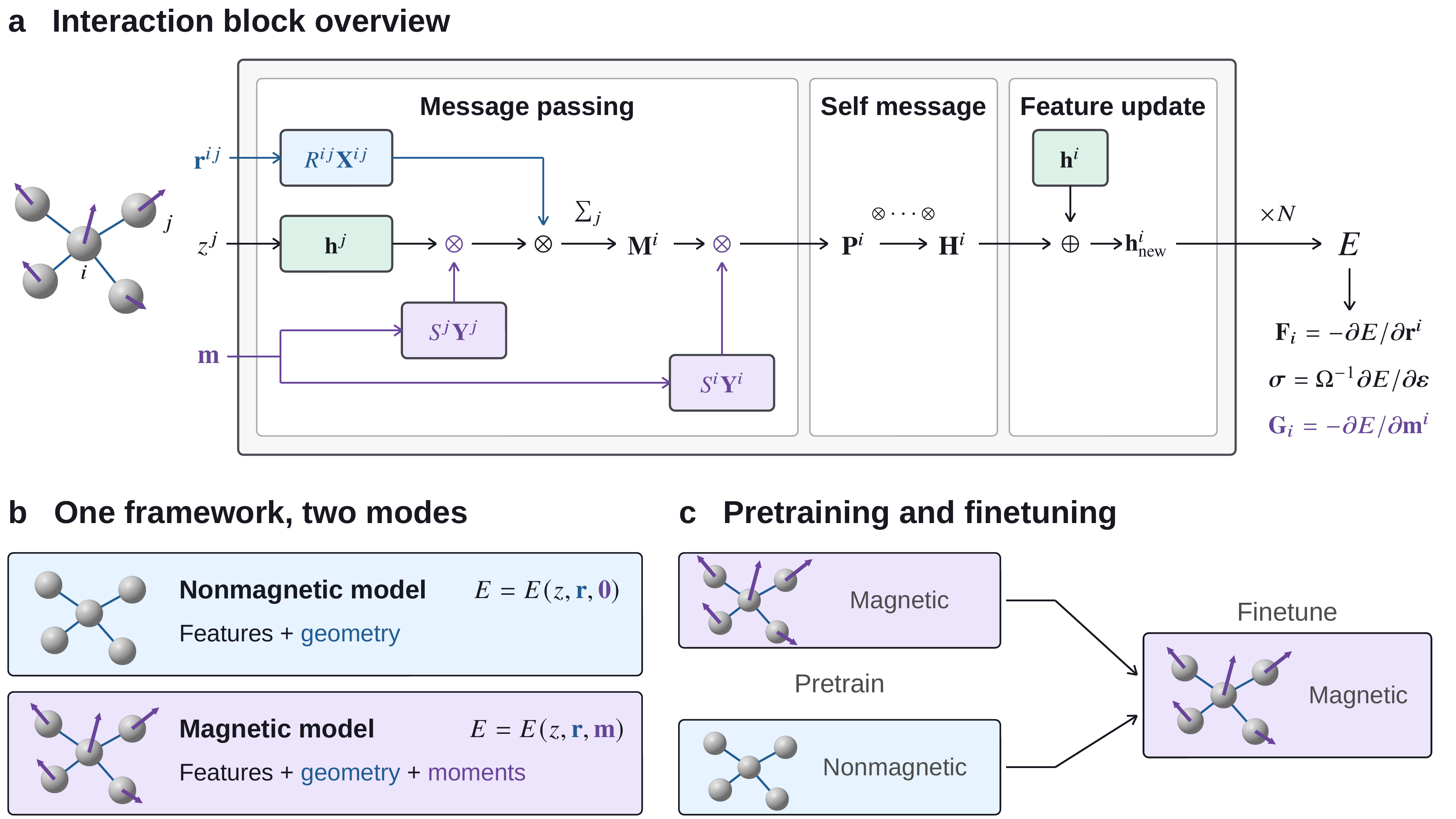}
    \caption{\textbf{Schematic of the \model{} architecture and pretraining strategy.}
    \textbf{a} Key operations in the interaction block.
    The atomic moment $\mathbf M^i$ combines neighbor features $\mathbf h^j$ with geometric and magnetic representations $R^{ij}\mathbf X^{ij}$ and $S^j\mathbf Y^j$, respectively.
    Coupling $\mathbf M^i$ to the central atom's magnetic representation $S^i\mathbf Y^i$ gives $\mathbf P^i$, whose tensor products form the hyper moment $\mathbf H^i$ for the feature update.
    \textbf{b} Setting all magnetic moments to zero reduces \model{} to the nonmagnetic CarNet architecture.
    \textbf{c} \model{} can be pretrained on datasets with or without magnetic moment labels and subsequently finetuned on magnetic systems.}
    \label{fig:architecture}
\end{figure*}

We first introduce the design principles and key features of \model{} (\fref{fig:architecture}), with a detailed description of the model architecture given in \hyperref[sec:methods]{Methods}.
\model{} describes the potential energy of a magnetic system as a function of atomic species $\{z^i\}$, positions $\{\mathbf r^i\}$, and local magnetic moments $\{\mathbf m^i\}$.
Each magnetic moment is a three-dimensional vector whose magnitude and orientation can vary with the local atomic environment.
We represent the system as an atomic graph, with each node carrying the atomic species and magnetic moment and each edge carrying the relative position vector $\mathbf r^{ij}=\mathbf r^j-\mathbf r^i$ between atoms within a cutoff radius.
The total energy is expressed as a sum of atomic contributions, $E=\sum_i\mathcal E^i$, each determined by the structural and magnetic environment of atom $i$.
Differentiating the total energy with respect to atomic positions, strain, and magnetic moments gives atomic forces, stress, and magnetic forces, respectively.

To describe magnetic interactions and their dependence on the local atomic environment, \model{} couples structural and magnetic information through irreducible Cartesian tensors (\fref{fig:architecture}a).
For each neighbor $j$ of atom $i$, we represent the relative position by a radial function $R^{ij}$ of the interatomic distance and a tensor $\mathbf X^{ij}$ constructed from the unit vector $\hat{\mathbf r}^{ij}$~\cite{wen2026reusable}.
Similarly, we represent the magnetic moment by a function $S^j$ of its magnitude and a tensor $\mathbf Y^j$ constructed directly from the moment vector $\mathbf m^j$.
Each interaction block combines these representations with the features of neighboring atoms, initially determined by their chemical species, and sums the resulting contributions to form the atomic moment $\mathbf M^i$.
Coupling $\mathbf M^i$ to the central magnetic representation $S^i\mathbf Y^i$ allows the model to describe environment-dependent magnetic interactions, such as Heisenberg exchange.
Further tensor products capture correlations among multiple neighbors.
Successive interaction blocks extend the range of these correlations beyond the immediate neighbors.
The atomic energies are predicted from time-reversal-even scalar features of the interaction blocks.

The construction of the interaction blocks ensures that the predicted energy respects the spatial and time-reversal symmetries of magnetic systems.
An important distinction between atomic positions and magnetic moments is that the former are polar vectors and the latter are axial vectors.
Consequently, although both transform identically under rotations, only atomic positions change sign under spatial inversion.
Conversely, time reversal changes the sign of magnetic moments while leaving atomic positions unchanged.
These transformation properties are summarized by
\begin{equation} \label{eq:energy:symmetry}
    \mathbf r^{\prime i}=R\mathbf r^i+\mathbf t,
    \qquad
    \mathbf m^{\prime i}=\eta\det(R)R\mathbf m^i,
\end{equation}
where $R\in O(3)$ is an orthogonal transformation, $\mathbf t$ is a translation, and $\eta=-1$ if the transformation includes time reversal and $+1$ otherwise.
In the absence of an external magnetic field, the energy predicted by \model{} is invariant under $E(3)$ transformations, time reversal, and permutations of identical atoms.

In addition to respecting these symmetries, the magnetic representation must accommodate vanishing local moments, for which the direction is undefined.
By constructing the magnetic tensors directly from the moment vector, \model{} avoids assigning an arbitrary direction to such a moment.
As the moment approaches zero, all magnetic tensors $\mathbf Y_l$ of rank $l>0$ vanish continuously, leaving only scalar contributions that can be absorbed into the structural weights.
When all magnetic moments vanish, \model{} thus reduces to the nonmagnetic CarNet architecture~\cite{chen2025atomistic} (\fref{fig:architecture}b).
This property allows the same architecture to be pretrained on datasets with or without magnetic moment labels and subsequently finetuned on magnetic systems (\fref{fig:architecture}c).

\subsection{Accuracy across magnetic material classes}
\label{sec:benchmark}

We train \model{} separately on publicly available datasets for FeAl~\cite{kotykhov2023constrained}, CrN~\cite{kotykhov2025actively}, and FePd~\cite{burov2027active}.
Supplementary Sec.~S1 gives the model architecture and training settings for each material.
We first evaluate energies, atomic forces, stresses, and, where available, magnetic forces against DFT on held-out configurations.
We then examine whether \model{} captures how lattice vibrations change with magnetic order in CrN and with lattice expansion in FePd.

For each of the three materials, \model{} gives the lowest reported test errors in energy, atomic forces, and stress among the potentials compared (\tref{tab:benchmarks}).
On FeAl, for example, \model{} achieves root-mean-square errors (RMSEs) of $0.39~\mathrm{meV/atom}$ for energy and $8.5~\mathrm{meV/\text{\AA}}$ for atomic forces, both approximately one third of the corresponding errors for NEP-Spin~\cite{chen2026nep}.
\model{} also gives the lowest reported magnetic-force RMSEs for both FeAl and CrN, with a nearly fivefold reduction relative to NEP-Spin for FeAl.
These results demonstrate that \model{} accurately describes both the structural response and the variation of energy with respect to the magnetic moment.

\begin{table}[htbp]
    \centering
    \caption{\textbf{Test errors for FeAl, CrN, and FePd.}
    Root-mean-square errors (RMSEs) are reported for energy $E$ (meV/atom), atomic forces $\mathbf F$ (meV/\AA), stress $\mathbf S$ (GPa), and magnetic forces $\mathbf G$ (meV/$\mu_B$).
    For FeAl and CrN, the magnetic-force RMSEs for \model{} are evaluated using only the $G_z$ component because both datasets contain collinear magnetic configurations with moments along $z$.}
    \label{tab:benchmarks}
    \begin{tabular}{llllll}
        \hline
        Dataset & Model    & $E$             & $\mathbf F$     & $\mathbf S$      & $\mathbf G$    \\
        \hline
        FeAl    & mMTP~\cite{kotykhov2023constrained}     & 4.03          & 48            & 0.79           & --             \\
                & mMACE~\cite{ho2026equivariant} & 2.69          & 11            & 0.26           & --             \\
                & NEP-Spin~\cite{chen2026nep} & 1.41 & 24.3 & 0.23 & 26.8 \\
                & \model{} & $\mathbf{0.39}$ & $\mathbf{8.5}$  & $\mathbf{0.11}$  & $\mathbf{5.4}$ \\
        \hline
        CrN     & mMTP~\cite{kotykhov2025actively}     & 1.7           & 108           & 0.40            & 64.0           \\
                & mMACE~\cite{ho2026equivariant} & 1.21          & 24            & 0.25           & 19.0           \\
                & \model{} & $\mathbf{0.55}$ & $\mathbf{16.7}$ & $\mathbf{0.11}$  & $\mathbf{12.2}$\\
        \hline
        FePd    & mMTP~\cite{burov2027active} & 1.72 & 121.4 & 0.58 & -- \\
                & \model{} & $\mathbf{0.65}$ & $\mathbf{12.4}$ & $\mathbf{0.10}$ & -- \\
        \hline
    \end{tabular}
\end{table}

\begin{figure*}[t]
    \centering
    \includegraphics[width=0.95\textwidth]{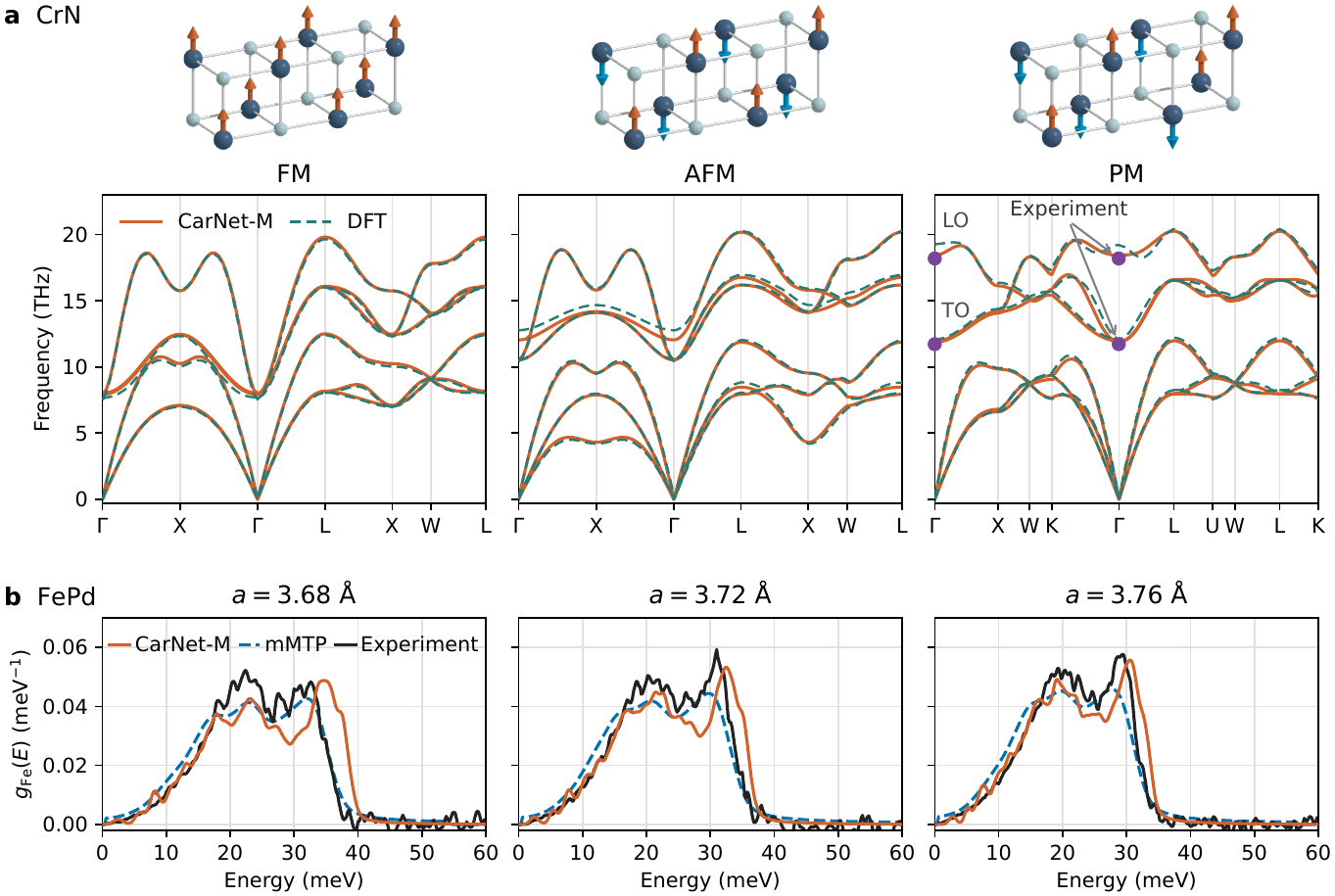}
    \caption{\textbf{Effects of magnetic order and lattice expansion on lattice vibrations.}
    \textbf{a} Phonon dispersions of rocksalt \ce{CrN}.
    In the AFM state, the Cr moments alternate in direction between successive (001) Cr planes.
    LO and TO denote longitudinal and transverse optical modes, respectively.
    The DFT results are from Ref.~\cite{kotykhov2025actively} for FM and AFM and from Ref.~\cite{zhou2014structural} for PM.
    The experimental frequencies at $\Gamma$ are from infrared measurements~\cite{zhang2010crn}.
    \textbf{b} Fe-partial vibrational density of states $g_{\mathrm{Fe}}(E)$ of disordered FePd.
    The mMTP and experimental spectra are from Refs.~\cite{burov2027active} and~\cite{priesenreis2025thermodynamic}, respectively.
    Each spectrum is normalized to unit area.}
    \label{fig:phonons}
\end{figure*}

\model{} captures the pronounced dependence of the phonon dispersion on magnetic order in rocksalt \ce{CrN} (\fref{fig:phonons}a).
We compare the ferromagnetic (FM), antiferromagnetic (AFM), and paramagnetic (PM) states at the same cubic geometry (see \hyperref[sec:methods]{Methods}).
In the DFT calculations~\cite{kotykhov2025actively}, the three optical branches meet at $\Gamma$ in the FM state and shift to higher frequencies in the AFM state, where the upper branch separates from the lower pair.
In the PM state, the separation between the upper branch and the lower pair is more pronounced near $\Gamma$~\cite{zhou2014structural}.
We include an electrostatic correction to account for the long-range dipole--dipole interactions responsible for this splitting (supplementary Sec.~S3).
\model{} closely follows the DFT dispersions for all three states, although it slightly underestimates the frequencies of the lower optical pair near $\Gamma$ in the AFM state.
For PM \ce{CrN}, the predicted transverse and longitudinal optical phonon frequencies at $\Gamma$ also agree well with those extracted from infrared transmission and reflection spectra of epitaxial \ce{CrN} films~\cite{zhang2010crn}.

\model{} also captures the experimentally observed softening of lattice vibrations as the lattice expands in disordered FePd (\fref{fig:phonons}b).
Nuclear resonant inelastic X-ray scattering measurements on \ce{Fe_{0.68}Pd_{0.32}} probe the Fe-partial vibrational density of states~\cite{priesenreis2025thermodynamic}.
For comparison, we calculate the corresponding spectra for disordered \ce{Fe22Pd10}, a composition close to that of the experimental sample (see \hyperref[sec:methods]{Methods}).
As the lattice parameter increases from 3.68 to $3.76~\text{\AA}$, the measured higher-energy peak shifts to lower energy.
Both \model{} and mMTP~\cite{burov2027active} reproduce this shift, but mMTP underestimates the peak height at all three lattice parameters.
\model{} reproduces the measured peak height and the low-energy rise more closely, although it overestimates the high-energy edge by a larger margin than mMTP.
The overestimate is largest at $a=3.68~\text{\AA}$, where it reaches $3.2~\mathrm{meV}$.

\subsection{One model for magnetic and nonmagnetic systems}
\label{sec:matpes}

We test whether including local magnetic moments as inputs improves the description of the potential energy surface across the diverse compositions and structures in MatPES v2025.2~\cite{kaplan2025foundational}.
For each of the PBE and r2SCAN datasets, we train one \model{} potential on the official training set after excluding configurations with missing Bader moments.
For comparison, we train a nonmagnetic CarNet baseline~\cite{chen2025atomistic} on the same configurations with matched training settings, using only the atomic structures as inputs.
\tref{tab:matpes} compares energy, force, and stress errors for the two models on the full test sets and separately on structures with vanishing and nonvanishing magnetic moments.

\begin{table}[htbp]
    \centering
    \caption{\textbf{Test errors on the MatPES datasets.}
    Mean absolute errors (MAEs) are reported for energy $E$ (meV/atom), atomic forces $\mathbf F$ (meV/\AA), and stress $\mathbf S$ (GPa).
    For each dataset, the same trained models are evaluated on the full test set and its two subsets.
    The zero-moment subset contains structures with vanishing magnetic moments on all atoms, and the nonzero-moment subset contains the remaining structures.}
    \label{tab:matpes}
    \begin{tabular}{cllcc}
        \hline
        Dataset & Subset &  & CarNet & \model{}         \\
        \hline
        \multirow{9}{*}{\shortstack[c]{MatPES\\PBE}} & \multirow{3}{*}{All} & $E$ & 27.0 & $\mathbf{18.0}$ \\
        &  & $\mathbf F$ & 111.2 & $\mathbf{103.8}$ \\
        &  & $\mathbf S$ & 0.607 & $\mathbf{0.551}$ \\
        \cline{2-5}
        & \multirow{3}{*}{Non-zero} & $E$ & 27.1 & 18.0 \\
        &  & $\mathbf F$ & 112.7 & 105.1 \\
        &  & $\mathbf S$ & 0.613 & 0.555 \\
        \cline{2-5}
        & \multirow{3}{*}{Zero} & $E$ & 20.6 & 20.7 \\
        &  & $\mathbf F$ & 56.4 & 53.3 \\
        &  & $\mathbf S$ & 0.268 & 0.262 \\
        \hline
        \multirow{9}{*}{\shortstack[c]{MatPES\\r2SCAN}} & \multirow{3}{*}{All} & $E$ & 25.2 & $\mathbf{22.8}$ \\
        &  & $\mathbf F$ & 136.1 & $\mathbf{131.6}$ \\
        &  & $\mathbf S$ & 0.683 & $\mathbf{0.650}$ \\
        \cline{2-5}
        & \multirow{3}{*}{Non-zero} & $E$ & 25.8 & 22.9 \\
        &  & $\mathbf F$ & 143.8 & 138.6 \\
        &  & $\mathbf S$ & 0.712 & 0.674 \\
        \cline{2-5}
        & \multirow{3}{*}{Zero} & $E$ & 18.3 & 22.2 \\
        &  & $\mathbf F$ & 62.4 & 65.5 \\
        &  & $\mathbf S$ & 0.355 & 0.371 \\
        \hline
    \end{tabular}
\end{table}

A single \model{} potential trained across compositions gives lower energy, force, and stress errors than nonmagnetic CarNet on each full test set.
The energy MAE decreases from 27.0 to $18.0~\mathrm{meV/atom}$ for PBE and from 25.2 to $22.8~\mathrm{meV/atom}$ for r2SCAN.
Much of the reduction in energy MAE comes from structures for which nonmagnetic CarNet makes large errors, including compounds containing Pu, Sm, Tb, or Nd and oxides containing Fe, Mn, or Ru.
On PBE, for example, the number of test structures with absolute energy errors above $200~\mathrm{meV/atom}$ falls from 305 for CarNet to 24 for \model{}.

The improvement in accuracy is concentrated in structures with nonzero magnetic moments (\tref{tab:matpes}).
Many of the compounds for which CarNet makes large errors contain elements with partially filled $d$ or $f$ shells that can support local magnetic moments.
In Fe and Mn oxides, for example, unpaired $3d$ electrons can give rise to sizable local moments, and exchange interactions make the energy sensitive to the relative alignment of neighboring moments even at fixed atomic positions~\cite{harrison2007heisenberg}.
CarNet assigns a single energy to a given atomic arrangement, while the explicit moments in \model{} allow it to distinguish configurations with different local moment magnitudes or alignments.
On structures with vanishing magnetic moments, most of which are relaxed nonmagnetic insulators, the two models give nearly identical energy MAEs for PBE, although \model{} gives a higher energy MAE for r2SCAN.
See supplementary Fig.~S2 for a breakdown of the errors as a function of magnetic moment magnitude.

By construction, \model{} reduces to nonmagnetic CarNet when all magnetic moments vanish (\fref{fig:architecture}b).
To verify that this property is reflected in the model accuracy, we train an additional \model{} potential on the MatPES PBE dataset with all magnetic moments set to zero during training and evaluation.
On the full PBE test set, the model achieves MAEs of $27.9~\mathrm{meV/atom}$ for energy, $113.4~\mathrm{meV/\text{\AA}}$ for forces, and $0.622~\mathrm{GPa}$ for stress, each within $3.5\%$ of the corresponding CarNet value in \tref{tab:matpes}.
These results demonstrate that the same architecture can be trained on datasets with or without magnetic moments, while benefiting from magnetic information when it is available.

\subsection{Data-efficient finetuning}
\label{sec:fe:transfer}

\begin{figure*}[htbp]
    \centering
    \includegraphics[width=0.90\textwidth]{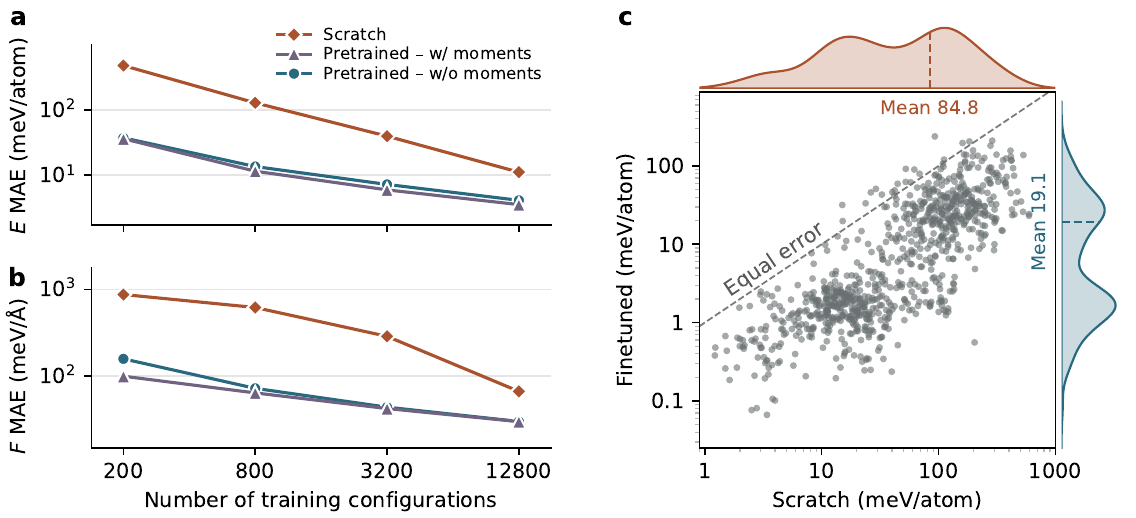}
    \caption{\textbf{Effect of pretraining on model performance.}
    \textbf{a,b} Test mean absolute errors (MAEs) in energy and atomic forces as a function of the number of Fe training configurations.
    The learning curves show averages over three independent runs.
    \textbf{c} Errors in predicting energy differences between magnetic states at fixed geometry.
    Both models are trained on 800 Fe configurations.
    Each point represents one test geometry, with $|\Delta\Delta E|$ averaged over all pairs of distinct magnetic states at that geometry.
    The horizontal and vertical axes show the errors for the model trained from scratch and the model finetuned after pretraining without magnetic moments, respectively.
    The dashed lines in the marginal distributions mark the means across geometries.
    The corresponding medians are 45.3 and $4.0~\mathrm{meV/atom}$.}
    \label{fig:fe:transfer}
\end{figure*}

We next examine how pretraining affects the amount of magnetic data needed for finetuning (\fref{fig:architecture}c).
The two MatPES PBE models described above differ in the magnetic information used during pretraining.
One was pretrained with magnetic moments, while the other had all moment inputs set to zero and therefore learned from atomic structures alone.
We finetune both models on the Fe dataset~\cite{rinaldi2024non} and train a third model from scratch using the same Fe configurations and magnetic moments.
MatPES contains only collinear magnetic configurations, whereas the Fe dataset also includes noncollinear states generated by rotating local moments at fixed geometry.
The Fe dataset thus tests whether the models can learn the energy dependence on moment orientation while describing multiple crystal phases and structures containing defects.

Both finetuned models give lower energy and force errors than training from scratch at every Fe training set size examined (\fref{fig:fe:transfer}a and b).
After finetuning on 800 Fe configurations, the model pretrained with moments reaches an energy MAE of $11.4~\mathrm{meV/atom}$ and a force MAE of $63.8~\mathrm{meV/\text{\AA}}$.
Training from scratch gives similar errors ($11.0~\mathrm{meV/atom}$ and $66.5~\mathrm{meV/\text{\AA}}$) with 12800 configurations, or 16 times as much Fe training data.
Remarkably, pretraining without magnetic moment labels recovers much of this improvement across all Fe training set sizes examined.
With 800 Fe training configurations, the resulting model achieves energy and force MAEs of $13.4~\mathrm{meV/atom}$ and $72.0~\mathrm{meV/\text{\AA}}$.
These errors are only $18\%$ and $13\%$ higher, respectively, than those obtained with moments during pretraining.

Why do the two models reach similar accuracy after finetuning on Fe, even though only one used magnetic moments during pretraining?
One possibility is that what the model learns about local atomic environments during pretraining also helps it learn how the energy depends on magnetic state during finetuning.
To isolate this dependence, we compare pairs of Fe states $A$ and $B$ with identical atomic positions and cell vectors but different magnetic moment magnitudes, orientations, or both.
The energy difference $\Delta E=E_B-E_A$ cancels any contribution that depends on geometry alone.
We quantify the error in the predicted energy difference as $\Delta\Delta E=\Delta E_{\rm model}-\Delta E_{\rm DFT}$.

With 800 Fe training configurations, pretraining on atomic structures alone reduces the error in magnetic energy differences at 831 of the 849 test geometries compared with training from scratch (\fref{fig:fe:transfer}c).
Across all 849 geometries, the mean absolute error falls from 84.8 to $19.1~\mathrm{meV/atom}$.
Including magnetic moments during pretraining further reduces this error to $16.7~\mathrm{meV/atom}$.
A similar trend is observed for changes in atomic forces (supplementary Table~S3).
This improvement at nearly every tested geometry supports the hypothesis that pretraining on atomic structures alone helps \model{} learn how the energy responds to local moments during finetuning.

\subsection{Magnetic properties of iron}
\label{sec:fe:energetics}

\begin{figure*}[tbh!]
    \centering
    \includegraphics[width=0.95\textwidth]{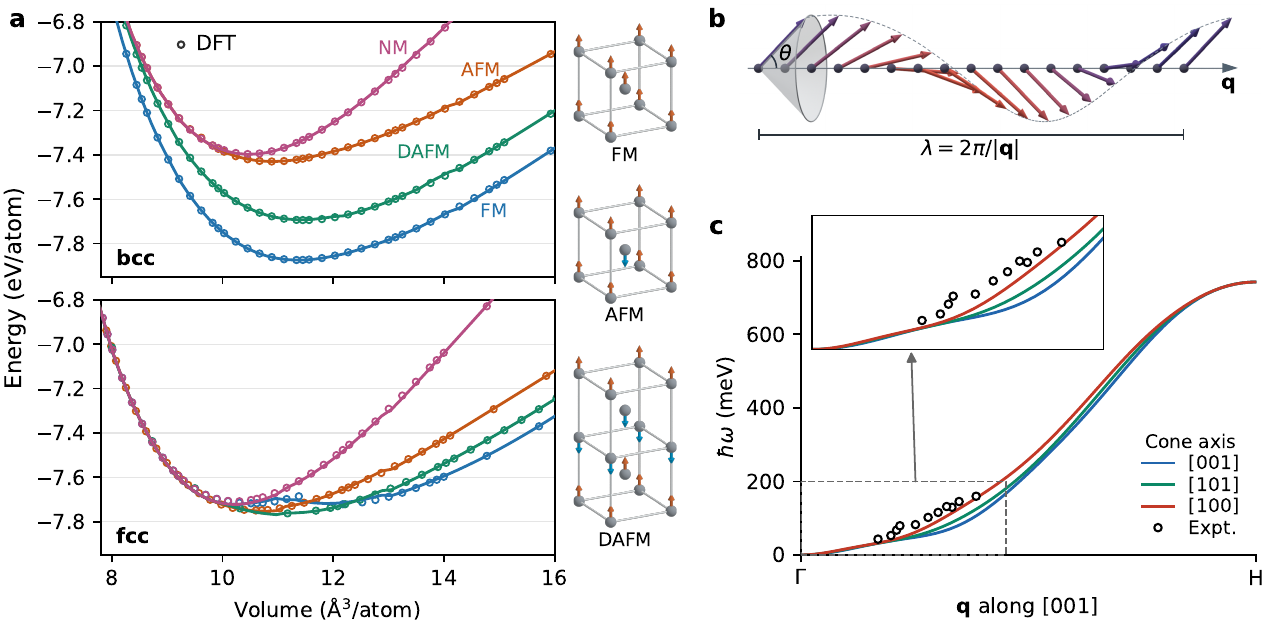}
    \caption{\textbf{Collinear and noncollinear magnetic energetics of iron.}
    \textbf{a} Energy--volume curves for bcc and fcc Fe.
    The magnetic structures are illustrated for bcc Fe, with analogous arrangements in fcc Fe.
    DFT results are from Ref.~\cite{rinaldi2024non}.
    \textbf{b} Schematic of a conical spin spiral with the cone axis parallel to the wave vector $\mathbf q$.
    Each sphere represents a (001) atomic layer in which all magnetic moments are parallel.
    The cone angle $\theta$ is exaggerated for clarity.
    \textbf{c} Magnon dispersion along $\Gamma$--H in bcc Fe for three cone axes at a cone angle of $\theta=10^\circ$.
    The inset shows the low-energy region enclosed by the dashed box.
    Experimental data are from neutron scattering measurements at $10~\mathrm{K}$~\cite{loong1984neutron}, with magnon energies reported as a function of $|\mathbf q|$ under the isotropic approximation.}
    \label{fig:fe:eos}
    \label{fig:fe:magnon}
\end{figure*}

An important feature of \model{} is that it describes changes in both the magnitude and orientation of local magnetic moments within a single energy model.
We examine these two aspects of the magnetic energy surface of iron through energy--volume curves and spin-wave dispersions, respectively.
At finite temperature, both types of magnetic fluctuations can contribute to the loss of ferromagnetic order.
We therefore also investigate how longitudinal spin fluctuations and atomic motion affect the predicted Curie temperature of bcc Fe.

We first test whether \model{} resolves the small energy differences between competing magnetic states in Fe (\fref{fig:fe:eos}a).
For all tests in this subsection, we use a single \model{} potential trained from scratch on the full Fe training set~\cite{rinaldi2024non}, rather than the subsets used in the preceding section.
At each volume, we relax the common moment magnitude for FM, AFM, and double-layer antiferromagnetic (DAFM) order while keeping the moment directions fixed.
For the nonmagnetic (NM) state, we set all local moments to zero.
In bcc Fe, the FM state lies well below the other states near its equilibrium volume of $11.32~\text{\AA}^3/\mathrm{atom}$.
In fcc Fe, the competing magnetic states are much closer in energy.
At the equilibrium volume of fcc Fe ($10.97~\text{\AA}^3/\mathrm{atom}$), \model{} correctly identifies DAFM as the lowest-energy state, only $17.6~\mathrm{meV/atom}$ below AFM.
As the lattice expands, \model{} reproduces the crossover from DAFM to FM predicted by DFT.
Under compression, \model{} also captures the collapse of local moments in AFM bcc Fe and in all three magnetic states of fcc Fe, where the moment magnitudes vanish and the corresponding energy--volume curves merge with the NM curve.

We next test how well the same \model{} potential predicts the energy cost of tilting neighboring moments in bcc Fe away from parallel alignment.
To isolate this transverse response, we fix the atomic positions and moment magnitudes and arrange the moments in a noncollinear spin spiral with wave vector $\mathbf q$ (\fref{fig:fe:magnon}b).
The energies of these spirals yield the magnon dispersion through the adiabatic frozen-magnon approach~\cite{halilov1998adiabatic} (see \hyperref[sec:methods]{Methods}).
For all three cone axes in \fref{fig:fe:magnon}c, \model{} captures the rise in magnon energy with $|\mathbf q|$ over the range probed by neutron scattering at $10~\mathrm{K}$~\cite{loong1984neutron}, although it generally underestimates the measured energies.
At a given $\mathbf q$, the three spin spirals differ only in their orientation relative to the lattice, while the angles between neighboring moments remain unchanged.
The predicted energies nearly coincide near $\Gamma$ and at H and differ most at intermediate wave vectors.

\begin{figure}[htb!]
    \centering
    \includegraphics[width=0.48\textwidth]{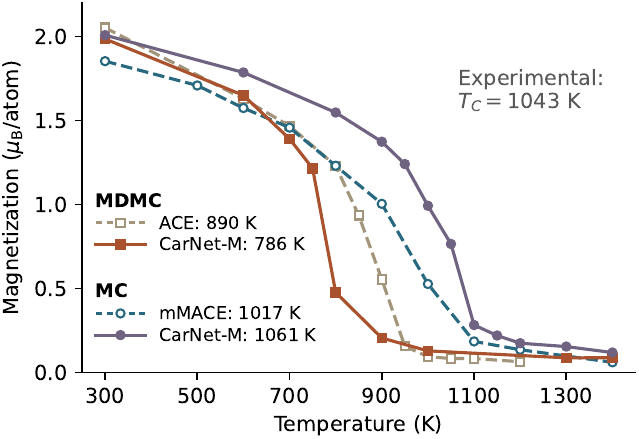}
    \caption{\textbf{Temperature dependence of magnetization in bcc Fe.}
    For clarity, we show only selected temperatures for \model{}.
    Monte Carlo (MC) simulations use a fixed lattice, whereas coupled molecular dynamics and Monte Carlo (MDMC) simulations allow atomic motion.
    In both \model{} simulations, the magnetic moments fluctuate in orientation and magnitude.
    The ACE results~\cite{rinaldi2024non}, mMACE results~\cite{ho2026equivariant}, and experimental Curie temperature~\cite{dinsdale1991sgte} are shown for comparison.}
    \label{fig:fe:curie}
\end{figure}

To investigate how atomic motion affects the Curie temperature $T_C$ of bcc Fe, we compare fixed-lattice Monte Carlo (MC) simulations with coupled molecular dynamics and Monte Carlo (MDMC) simulations~\cite{rinaldi2024non} (see \hyperref[sec:methods]{Methods}).
In both simulations, the magnetic moments fluctuate in orientation and magnitude.
For each simulation, we estimate $T_C$ by fitting the magnetization in the ordered phase to the standard critical power law $m(T)=A(1-T/T_C)^\beta$~\cite{kouvel1968magnetic}.
On the fixed lattice, \model{} predicts $T_C=1061~\mathrm K$, close to the experimental value of $1043~\mathrm K$, whereas allowing the atoms to move lowers the predicted $T_C$ to $786~\mathrm K$ (\fref{fig:fe:curie}).

To determine whether this decrease depends on longitudinal spin fluctuations, we repeat both simulations with the moment magnitudes fixed at $2.193~\mu_B$ and again find a lower $T_C$ in MDMC than in MC (supplementary Fig.~S3).
We then compare the energy cost of reversing a single magnetic moment in ferromagnetically aligned Fe on the ideal and thermally displaced lattices.
Reversing one moment costs approximately $510~\mathrm{meV}$ on the thermally displaced lattices, compared with $820~\mathrm{meV}$ on the ideal lattice (supplementary Sec.~S6).
Thermal displacements thus make ferromagnetic alignment easier to disrupt, helping explain why \model{} predicts a lower transition temperature when the atoms can move.

\subsection{Structural pathways and targeted refinement in iron}
\label{sec:fe:pathways}

During a structural transformation, the relative stability of competing magnetic states can change as the lattice deforms.
Conversely, changes in magnetic order can alter the relative stability of crystal structures and the energy barriers between them.
We use two structural transformations in Fe to test how well \model{} captures this coupling and to demonstrate how examining the energetics of individual magnetic states can reveal deficiencies in the potential and guide its refinement.

\begin{figure*}[thb!]
    \centering
    \includegraphics[width=0.95\textwidth]{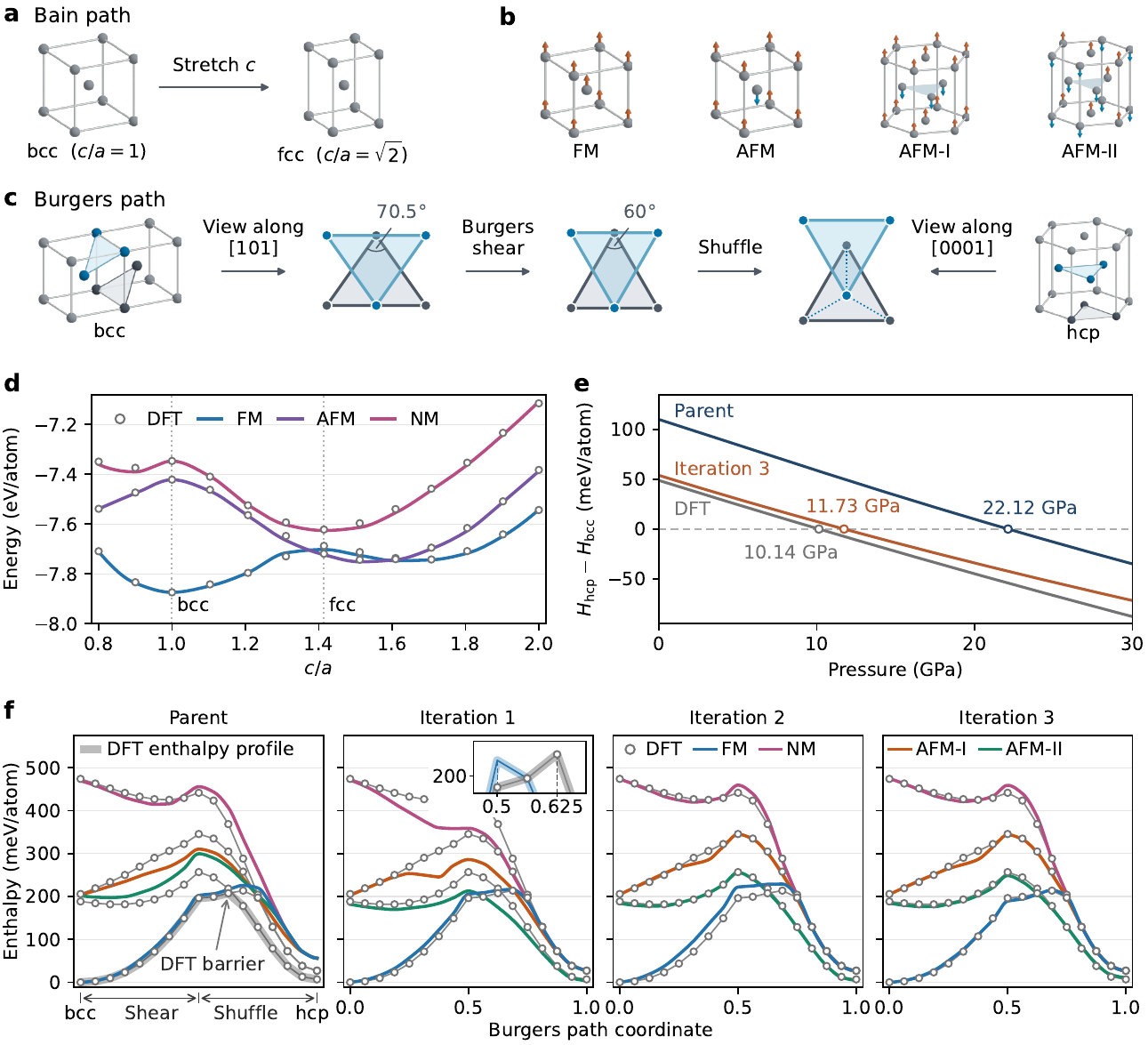}
    \caption{\textbf{Structural transformations and magnetic ordering in iron.}
    \textbf{a} Bain path connecting bcc and fcc Fe through a tetragonal distortion at fixed volume.
    \textbf{b} Magnetic structures of bcc and hcp Fe.
    In hcp Fe, moment directions alternate between successive basal planes in AFM-I and between adjacent rows within each basal plane in AFM-II~\cite{steinleneumann1999first}.
    \textbf{c} Burgers path connecting bcc and hcp Fe.
    The shear makes the highlighted triangles equilateral, and the shuffle shifts alternate layers into hcp stacking.
    \textbf{d} Energy along the Bain path.
    The DFT energies at fixed volume are reconstructed from the published Fe dataset~\cite{rinaldi2024non} (supplementary Sec.~S7).
    \textbf{e} Enthalpy of AFM-II hcp Fe relative to FM bcc Fe as a function of pressure.
    \textbf{f} Enthalpy along the Burgers path before and after successive rounds of finetuning.
    Enthalpies are referenced to FM bcc Fe.
    The thick gray line follows the lowest DFT enthalpy among the four magnetic states at each point along the path.
    The maximum of this profile defines the enthalpy barrier.
    The inset compares the predicted and DFT enthalpy profiles near the barrier.}
    \label{fig:fe:transformations}
\end{figure*}

We first examine this dependence along the Bain path~\cite{bain1924nature}, which connects bcc and fcc Fe through a tetragonal distortion (\fref{fig:fe:transformations}a).
We vary the axial ratio $c/a$ at fixed atomic volume and relax the common moment magnitude separately for the FM and AFM orderings shown in \fref{fig:fe:transformations}b.
We also compare the energies of these two states with that of NM Fe, in which all local magnetic moments are zero.
DFT calculations show that both the FM and AFM states lie below the NM state in energy over the entire range of $c/a$ examined (\fref{fig:fe:transformations}d).
FM has the lowest energy at bcc, whereas AFM lies slightly below FM at fcc.
\model{} reproduces this change in magnetic ordering and closely follows all three DFT energy curves.
This agreement is perhaps unsurprising, since the Fe dataset includes configurations sampled along the Bain path~\cite{rinaldi2024non}.

A more stringent test is the relative stability of bcc and hcp Fe under pressure.
Under compression, Fe undergoes a structural transformation from bcc to hcp accompanied by the loss of ferromagnetic order~\cite{mathon2004dynamics}.
At a given pressure $P$, the relative stability of the two phases is determined by their enthalpies, which depend on both the crystal structure and the magnetic state.
For the bcc--hcp transformation, we consider FM, NM, and two antiferromagnetic orderings, AFM-I and AFM-II (\fref{fig:fe:transformations}b).
For each phase and magnetic ordering, we first relax the magnetic moment magnitudes at fixed volume $V$ to obtain the energy--volume curve $E(V)$.
We then determine the static-lattice enthalpy by minimizing over volume,
\begin{equation}
    H(P) = \min_V \left[E(V) + PV\right].
\end{equation}
Our DFT calculations (see supplementary Sec.~S7) predict an enthalpy crossing between FM bcc Fe and AFM-II hcp Fe at $10.14~\mathrm{GPa}$ (\fref{fig:fe:transformations}e).
This crossing defines the transition pressure, below which FM bcc Fe is more stable and above which AFM-II hcp Fe is more stable.
\model{}, however, predicts a crossing pressure of $22.12~\mathrm{GPa}$, more than twice the DFT value.

To improve the description of phase competition, we first finetune \model{} on DFT energies and forces for bcc and hcp Fe.
For each phase, we sample all four magnetic states at different volumes and vary the moment magnitudes for the FM and AFM orderings (see supplementary Sec.~S7 for data selection and finetuning procedures).
We then test whether finetuning \model{} on these two phases also improves its description of intermediate structures along the Burgers path~\cite{burgers1934process,johnson2008nonadiabaticity} from bcc to hcp Fe (\fref{fig:fe:transformations}c).
At the hcp endpoint, the AFM-II state retains finite local magnetic moments in DFT but relaxes to the NM state in the parent \model{} model (\fref{fig:fe:transformations}f, Parent).
Remarkably, finetuning on bcc and hcp Fe alone restores finite magnetic moments in AFM-II and yields an enthalpy barrier of $205.4~\mathrm{meV/atom}$, close to the DFT value of $207.5~\mathrm{meV/atom}$ (\fref{fig:fe:transformations}f, Iteration~1).

The agreement in barrier height, however, conceals substantial errors in the energetics of the competing magnetic states.
The model places the maximum at the end of the shear, whereas DFT places it during the shuffle (\fref{fig:fe:transformations}f, inset).
The individual enthalpy curves further reveal substantial underestimation of the NM and AFM-I enthalpies near the end of the shear.
Guided by these errors, we select intermediate structures that lie off the prescribed Burgers path but have local atomic environments similar to those encountered along it (supplementary Sec.~S7).
In the second iteration, we finetune \model{} on these structures in the NM and AFM-I states.
This improves the description of both states as well as AFM-II, but the model now overestimates the FM enthalpy near the end of the shear and into the shuffle (\fref{fig:fe:transformations}f, Iteration~2).
As FM remains the preferred state in this region, the predicted barrier increases to $224.4~\mathrm{meV/atom}$.
We therefore perform a third round of finetuning with additional FM and AFM-I configurations selected using the same procedure.
The resulting model reproduces the change from FM to AFM-II and predicts a barrier of $204.9~\mathrm{meV/atom}$ at the same path coordinate as DFT (\fref{fig:fe:transformations}f, Iteration~3).
Across all four magnetic states, the MAE in relative enthalpy decreases from $26.0~\mathrm{meV/atom}$ for the parent model to $4.3~\mathrm{meV/atom}$ after three iterations of finetuning.

We now return to the pressure at which hcp Fe becomes more stable than bcc Fe.
After three iterations of finetuning, the predicted enthalpy crossing shifts from 22.12 to $11.73~\mathrm{GPa}$, within $1.6~\mathrm{GPa}$ of the DFT value (\fref{fig:fe:transformations}e).
The refined potential further reveals that the Burgers shear alone is insufficient to induce the change in magnetic order.
By the end of the shear, the volume has decreased by $7\%$ and the atomic layers have become triangular, yet FM remains lower in enthalpy than AFM-II by $60~\mathrm{meV/atom}$.
AFM-II becomes more stable than FM only when the layers shuffle at fixed cell shape and volume, revealing the role of stacking in the change of magnetic order along this path.
These results illustrate how resolving the energetics of competing magnetic states can expose deficiencies that are difficult to identify from the transformation barrier alone.
Using these deficiencies to guide data selection, we improve the description of both phase competition under pressure and the evolution of magnetic order along the transformation path by finetuning on DFT energies and atomic forces from only 71 additional configurations.

\subsection{Speed and memory scaling}
\label{sec:scaling}

\begin{figure}[tbh!]
    \centering
    \includegraphics[width=0.45\textwidth]{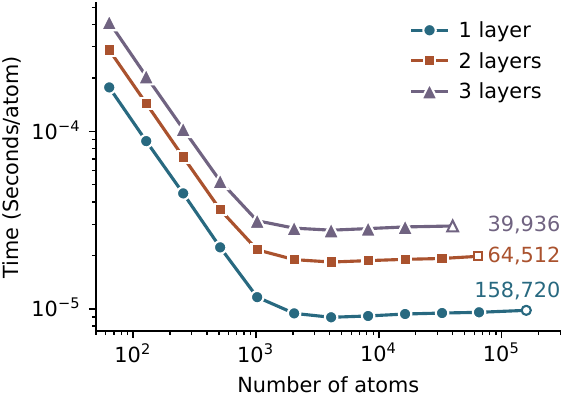}
    \caption{\textbf{Inference time of \model{} as a function of system size.}
    Timings include energy, atomic forces, and magnetic forces for bcc Fe supercells on a 32~GB NVIDIA RTX~5090 GPU.
    Open symbols and their accompanying labels indicate the largest system size accommodated in GPU memory for each model.}
    \label{fig:scaling}
\end{figure}

We next evaluate the inference speed and memory requirements of \model{}.
We compare three models trained on the MatPES dataset with one, two, or three message-passing layers.
All three use 128 feature channels and a $6~\text{\AA}$ neighbor cutoff.
Supplementary Sec.~S8 gives the timing protocol, model hyperparameters, and parameter counts.
We benchmark these models on bcc Fe supercells of increasing size using a single NVIDIA RTX~5090 GPU (\fref{fig:scaling}).
For all three models, the inference time per atom initially decreases with increasing system size as the GPU is more fully utilized.
Beyond approximately 2048 atoms, it becomes nearly constant, indicating linear scaling of the total inference time.
For the two-layer model, the inference time remains close to $19~\mu\mathrm{s}$ per atom up to 64512 atoms, the largest system tested that fits in GPU memory.
For a 2048-atom system, this corresponds to approximately $2.2~\mathrm{ns}$ of spin dynamics per day, assuming a time step of $1~\mathrm{fs}$ and one model evaluation per step.

For comparison, the original two-layer nonmagnetic CarNet~\cite{chen2025atomistic} can accommodate up to 3584 Fe atoms on the same 32~GB GPU and requires $69.2~\mu\mathrm{s}$ per atom for a 2048-atom system.
Despite also computing magnetic forces, two-layer \model{} can accommodate 18 times as many atoms and is 3.7 times faster for the 2048-atom system.
These gains in speed and memory efficiency stem in part from the use of specialized Triton kernels for natural tensor products in \model{} instead of the pure PyTorch implementation in CarNet.
These results demonstrate the feasibility of atomistic simulations with explicit magnetic degrees of freedom for systems containing tens of thousands of atoms on a single GPU.

\section{Discussion}

In this work, we have developed \model{}, a magnetic interatomic potential based on irreducible Cartesian tensors.
By constructing magnetic tensors directly from local magnetic moment vectors, \model{} accommodates variations in both moment magnitude and orientation, including the limit of vanishing moments.
The resulting potential energy surface captures the coupling between atomic and magnetic degrees of freedom and provides a consistent description of energies, atomic forces, stresses, and magnetic forces.
The ability of \model{} to recover its nonmagnetic counterpart when all magnetic moments vanish further enables pretraining on atomistic datasets without magnetic moment labels.
After finetuning on Fe, models pretrained with and without these labels achieve similar accuracy, even for predicting energy differences between magnetic states at fixed geometry.

\model{} takes local magnetic moments as inputs, yet these moments are not uniquely defined in DFT.
Different schemes for partitioning the magnetization density among atoms yield different local moments.
To assess the sensitivity of \model{} predictions to this choice, we train two models on the same MatPES configurations using magnetic moments obtained from two partitioning schemes, Bader~\cite{bader1991quantum} and DDEC6~\cite{gabaldonlimas2016introducing}.
When each model is evaluated with the same moment definition used in training, the test MAEs for energy, forces, and stress differ by at most $1.4\%$ between assignments.
This close agreement may be attributed to the strong correlation between the two moment assignments (Pearson $r=0.99$), although DDEC6 assigns slightly larger moment magnitudes on average (supplementary Sec.~S9).
These results suggest that either assignment can be used effectively when applied consistently.
Whether datasets generated using different moment definitions can be combined to train a single magnetic potential without sacrificing accuracy remains an open question.

Pretraining \model{} on atomic structures alone offers a way to circumvent this difficulty.
Existing large-scale atomistic datasets~\cite{barrosoluque2024open,kaplan2025foundational,cavignac2026ai} cover diverse chemical compositions and local atomic environments and can be exploited even when magnetic moments are unavailable or inconsistently defined.
The pretrained model could then be finetuned on a smaller dataset containing explicit magnetic moments.
This strategy could substantially reduce the amount of magnetic training data required to develop magnetic foundation models.
The extent to which the benefits observed for Fe generalize to materials with different magnetic interactions and ordering mechanisms warrants further investigation.

An important consideration in applying this strategy is how to construct the magnetic dataset for finetuning.
Given a limited computational budget, how should we balance structural and magnetic diversity in this dataset?
Our study of the bcc--hcp transformation in Fe illustrates how examining the relative energies of competing magnetic states can reveal deficiencies in the potential and guide the selection of additional training configurations.
In practice, uncertainty quantification~\cite{dai2025uncertainty} could guide this selection before additional DFT calculations are performed.
Uncertainties in transverse magnetic forces have been used to select configurations for active learning~\cite{cheng2026tangent}.
A complementary approach would be to estimate uncertainties in energy differences between magnetic states at fixed geometry.
Large uncertainties in these differences could indicate the need for additional magnetic configurations even when the atomic structure is well represented in the training data.
These uncertainty estimates could thus guide the balance between structural and magnetic diversity in active learning.

In the present work, we have examined the interplay between atomic structure and magnetic order.
A natural extension is to investigate the coupled time evolution of atomic positions and magnetic moments.
The availability of both atomic and magnetic forces from a common energy surface provides a basis for coupled spin--lattice dynamics.
Such simulations could help elucidate the mechanisms and rates of energy transfer between magnons and phonons and the role of this energy exchange in dynamical processes such as ultrafast demagnetization and thermal transport.

\section{Methods}
\label{sec:methods}

\subsection{Model architecture}
\label{sec:methods:architecture}

Built on the Cartesian tensor network architecture of CarNet~\cite{chen2025atomistic}, \model{} represents the potential energy of a system as a function of atomic species, atomic positions, and local magnetic moment vectors.

\textbf{Structural embedding.}
Each atom $i$ in the graph carries its atomic number $z^i$, position $\mathbf r^i$, and magnetic moment $\mathbf m^i$.
Edges connect atoms within a cutoff radius $r_{\mathrm{cut}}$.
At layer $s$, the features $\mathbf h^{i,s}_{ul\tau}$ are irreducible Cartesian tensors, also called natural tensors.
Here $u$ labels the channel, $l$ the tensor rank, and $\tau=\pm1$ the sign under time reversal.
A learnable embedding matrix $W$ maps each atomic number to time-reversal-even scalars ($l=0$, $\tau=+1$),
\begin{equation}  \label{eq:embedding}
    \mathbf h^{i,0}_{u0+}=W_{u z^i}.
\end{equation}

For each edge $(i,j)$, we decompose the relative position vector $\mathbf r^{ij}=\mathbf r^j-\mathbf r^i$ into the distance $r^{ij}=\lVert\mathbf r^{ij}\rVert$ and the direction $\hat{\mathbf r}^{ij}=\mathbf r^{ij}/r^{ij}$.
We denote the irreducible (symmetric and traceless) part of the $l$-fold tensor product $\mathbf v\otimes\cdots\otimes\mathbf v$ by $\operatorname{NT}_l(\mathbf v)$~\cite{wen2026reusable}.
The geometric natural tensors are given by $\mathbf X_l^{ij}=\operatorname{NT}_l(\hat{\mathbf r}^{ij})$.
For the first three ranks,
\begin{equation}  \label{eq:geometry:angular}
    \mathbf X^{ij}_0=1,
    \quad
    \mathbf X^{ij}_1=\hat{\mathbf r}^{ij},
    \quad
    \mathbf X^{ij}_2
    =
    \hat{\mathbf r}^{ij}\otimes\hat{\mathbf r}^{ij}
    -\frac{1}{3}\mathbf I.
\end{equation}
We expand the interatomic distance $r=r^{ij}$ in a set of radial basis functions,
\begin{equation}  \label{eq:geometry:radial}
    B_u(r)
    =
    \sum_{\beta=0}^{N_\beta}
    W_{u\beta}
    Q_\beta\left(\frac{r}{r_{\mathrm{cut}}}\right)
    f_{\mathrm c}\left(\frac{r}{r_{\mathrm{cut}}}\right),
\end{equation}
where $Q_\beta$ is a Chebyshev polynomial of the first kind, $f_{\mathrm c}$ is a smooth cutoff function, and $W_{u\beta}$ are learnable weights.
Multilayer perceptrons map this basis to radial functions $R^{ij}$, giving the edge representation $R^{ij}\mathbf X_l^{ij}$.

\textbf{Magnetic embedding.}
Unlike the relative position vector between two distinct atoms, a local magnetic moment can vanish.
The unit vector $\hat{\mathbf m}^i=\mathbf m^i/\lVert\mathbf m^i\rVert$ is then undefined.
We therefore scale the magnetic moment as $\widetilde{\mathbf m}^{\,i}=\mathbf m^i/m_0$, where $m_0$ is a fixed positive scale, such as the root-mean-square magnetic moment in the training set.
The magnetic natural tensors are given by $\mathbf Y_l^i=\operatorname{NT}_l(\widetilde{\mathbf m}^{\,i})$.
For the first three ranks,
\begin{equation}  \label{eq:moment:angular}
    \mathbf Y^i_0=1,\quad
    \mathbf Y^i_1=\widetilde{\mathbf m}^{\,i},\quad
    \mathbf Y^i_2
    =
    \widetilde{\mathbf m}^{\,i}\otimes\widetilde{\mathbf m}^{\,i}
    -\frac{1}{3}\lVert\widetilde{\mathbf m}^{\,i}\rVert^2\mathbf I.
\end{equation}
Since $\operatorname{NT}_l$ is homogeneous of degree $l$, all tensors $\mathbf Y_l^i$ with $l>0$ vanish continuously as $\mathbf m^i$ approaches zero.

The tensors $\mathbf Y_l^i$ already depend on the moment magnitude $m^i=\lVert\mathbf m^i\rVert$ through the factor $(m^i)^l$.
To learn a more flexible dependence on the magnitude, we expand $m=m^i$ in a magnetic radial basis,
\begin{equation}  \label{eq:moment:radial}
    C_u(m)
    =
    \sum_{\beta=0}^{N_\beta^{m}}
    V_{u\beta}
    Q_\beta\!\left(\min\!\left\{\frac{m^2}{m_{\max}^2},1\right\}\right),
\end{equation}
where $V_{u\beta}$ are learnable weights and $m_{\max}$ is the upper bound of the magnetic radial expansion.
We can estimate $m_{\max}$ as $1.1\max_i m^i+0.1\,\mu_{\mathrm B}$, taking the maximum over all atoms in the training set.
We use $m^2$ because, unlike $m$, it is differentiable with respect to the Cartesian components of the magnetic moment at zero.
For $m>m_{\max}$, the argument of $Q_\beta$ remains at unity while $\mathbf Y_l^i$ retains its full dependence on the moment magnitude.
Multilayer perceptrons map this basis to the radial functions $S^i$, giving the magnetic representation $S^i\mathbf Y_l^i$.

Constructing the magnetic natural tensors directly from the scaled moment vector and using the squared moment magnitude in the radial expansion together ensure that the magnetic representation is smooth at $\mathbf m^i=\mathbf 0$.
In this limit, only the scalar contribution $S^i(0)\mathbf Y_0^i$ survives, and the magnetic force on atom $i$ remains well defined.
When all magnetic moments vanish, these scalar factors can be absorbed into the structural weights, and \model{} reduces to the nonmagnetic form of CarNet.

\textbf{Atomic moment.}
In each interaction layer, we couple the incoming feature $\mathbf h^j_{u l_h\tau_h}$ of each neighbor $j$ to its magnetic representation $S^j\mathbf Y^j_{l_y}$ and the geometric representation $R^{ij}\mathbf X^{ij}_{l_x}$ of the edge $(i,j)$.
Summing over the neighbors $\mathcal N_i$ of atom $i$ gives the atomic moment
\begin{equation}  \label{eq:neighbor:moment}
    \begin{aligned}
        \mathbf M^i_{u l_m\tau_m}
        &= \frac{1}{\sqrt{\lvert\mathcal N\rvert}}
        \sum_{j\in\mathcal N_i}
        \big[\mathbf h^j_{u l_h\tau_h}
        \hat\otimes (S^j\mathbf Y^j_{l_y})\big]
        \hat\otimes (R^{ij}\mathbf X^{ij}_{l_x}) \\
        &= \frac{1}{\sqrt{\lvert\mathcal N\rvert}}
        \sum_{j\in\mathcal N_i}
        S^j R^{ij}
        \big[\mathbf h^j_{u l_h\tau_h}
        \hat\otimes \mathbf Y^j_{l_y}\big]
        \hat\otimes \mathbf X^{ij}_{l_x},
    \end{aligned}
\end{equation}
where $\lvert\mathcal N\rvert$ is the mean number of neighbors per atom in the training set and $\hat\otimes$ denotes the natural tensor product.
The second equality follows from the bilinearity of each tensor product.

The two successive tensor products in \eref{eq:neighbor:moment} determine the output rank $l_m$.
In each product, two input tensors of ranks $l_1$ and $l_2$ can couple to give an output tensor of rank $l_3$ satisfying
\begin{equation}  \label{eq:rank:selection}
    \lvert l_1-l_2\rvert\leq l_3\leq l_1+l_2.
\end{equation}
The triplet $(l_1,l_2,l_3)$ defines a tensor-product path.
While \eref{eq:rank:selection} specifies the allowed paths under proper rotations, we must also account for spatial inversion and time reversal.
In general, tensors of a given rank can be polar or axial and either even or odd under time reversal, giving four symmetry sectors.
To reduce computational cost, we retain only time-reversal-even polar tensors and time-reversal-odd axial tensors.
Both the geometric and magnetic representations satisfy this restriction.
To preserve these two sectors throughout the network, we require $l_1+l_2-l_3$ to be even.
The time-reversal parity $\tau$ distinguishes the two sectors, with $\tau_3=\tau_1\tau_2$ for each tensor product.
We linearly combine contributions from different paths with the same output rank and time-reversal parity.

We then couple the atomic moment $\mathbf M^i$ to the magnetic representation of the central atom $i$,
\begin{equation}  \label{eq:central:moment}
    \mathbf P^i_{u l_p\tau_p}
    =
    \mathbf M^i_{u l_m\tau_m} \hat\otimes (S^i\mathbf Y^i_{l_y'}).
\end{equation}
This construction can represent Heisenberg-like exchange interactions proportional to $\mathbf m^i\cdot\mathbf m^j$, as well as more general magnetoelastic and many-body interactions.

\textbf{Hyper moment.}
To incorporate correlations among different neighbors, we couple $\nu$ factors of $\mathbf P^i$ to form the hyper moment of degree $\nu$,
\begin{equation}  \label{eq:hyper:moment}
    \mathbf H^i_{ul\tau}
    =
    \mathbf P^i_{ul_1\tau_1}
    \hat\otimes\cdots\hat\otimes
    \mathbf P^i_{ul_\nu\tau_\nu}.
\end{equation}
Expanding the neighbor sums gives terms involving the central atom and up to $\nu$ distinct neighbors.
For example, at $\nu=2$, coupling two Heisenberg-like contributions gives terms proportional to $(\mathbf m^i\cdot\mathbf m^j)(\mathbf m^i\cdot\mathbf m^k)$.
These correspond to biquadratic exchange for $j=k$ and three-site four-spin exchange for $j\ne k$~\cite{kronlein2018magnetic,hoffmann2020systematic}.
In subsequent layers, the incoming atomic features already encode information about their own neighborhoods, further increasing the effective body order.

\textbf{Feature update.}
At each interaction layer $s$, we linearly combine hyper moments of different degrees $\nu$ with the same rank and time-reversal parity to obtain $\mathbf H^{i,s}_{ul\tau}$.
We then update the atomic features by combining the hyper moments with the features from the previous layer $s-1$ through a residual connection,
\begin{equation}  \label{eq:feature:update}
    \mathbf h^{i,s}_{ul\tau}
    =
    \mathbf H^{i,s}_{ul\tau}
    +
    \sum_{u'}W_{uu'l}
    \mathbf h^{i,s-1}_{u'l\tau},
\end{equation}
where $W_{uu'l}$ are learnable weights.

\textbf{Energy readout and derivatives.}
To ensure invariance under rotations, spatial inversion, and time reversal, we use only time-reversal-even scalar features ($l=0$, $\tau=+1$) in the energy readout.
Summing their contributions over all $N_{\mathrm{layer}}$ interaction layers gives the environment-dependent atomic energy,
\begin{equation}  \label{eq:atomic:energy}
    \mathcal E^i_{\mathrm{ML}}
    =
    \sum_{s=1}^{N_{\mathrm{layer}}}
    V_s\left(\mathbf h^{i,s}_{u0+}\right),
\end{equation}
where $V_s$ is a linear map for the intermediate layers and a multilayer perceptron for the final layer.

We obtain the total energy by rescaling the learned atomic energies and adding a one-body reference,
\begin{equation}  \label{eq:total:energy}
    E
    =
    \sum_i \mathcal E^i,
    \qquad
    \mathcal E^i =
    \sigma \mathcal E^i_{\mathrm{ML}}
    +
    E_{0,z^i}(m^i).
\end{equation}
Here, $\sigma$ is an energy scale factor.
Following mMACE~\cite{ho2026equivariant}, we allow the one-body reference $E_{0,z^i}(m^i)$ to depend on both the atomic species and the magnetic moment magnitude (supplementary Sec.~S2).

Differentiating the total energy with respect to atomic positions $\mathbf r^i$, strain $\boldsymbol\epsilon$, and magnetic moments $\mathbf m^i$ gives the atomic forces, stress, and magnetic forces, respectively,
\begin{equation}  \label{eq:model:derivatives}
    \mathbf F_i
    =
    -\frac{\partial E}{\partial\mathbf r^i},
    \qquad
    \mathbf S
    =
    \frac{1}{\Omega}
    \frac{\partial E}{\partial\boldsymbol\epsilon},
    \qquad
    \mathbf G_i
    =
    -\frac{\partial E}{\partial\mathbf m^i},
\end{equation}
where $\Omega$ is the cell volume.

\subsection{Datasets}

The \ce{FeAl}~\cite{kotykhov2024fitting}, \ce{CrN}~\cite{kotykhov2025actively}, \ce{FePd}~\cite{burov2027active}, and \ce{Fe}~\cite{rinaldi2024non} datasets contain 2632, 2423, 6296, and 68994 configurations, respectively.
All four datasets provide atomic magnetic moments, energies, and atomic forces.
Stresses are available for \ce{FeAl}, \ce{CrN}, and \ce{FePd}, and magnetic forces are available for \ce{FeAl} and \ce{CrN}.
For \ce{Fe}, we exclude the 15 configurations that each contain a single isolated atom.
We randomly split each of the four datasets into training, validation, and test sets in a ratio of 8:1:1.

The MatPES v2025.2 dataset~\cite{kaplan2025foundational} provides energies, atomic forces, and stresses for both PBE and r2SCAN.
Unless otherwise specified, we use Bader moments and exclude configurations for which these moments are unavailable.
For the comparison between Bader and DDEC6 moments, we further restrict the datasets to configurations with both moment assignments.
We retain the original training, validation, and test splits.

\subsection{Model training}

For each dataset, we train a separate \model{} potential with different architecture hyperparameters, such as the number of message-passing layers and the maximum tensor rank (supplementary Table~S1).
The model is trained by minimizing a weighted sum of losses in energy, atomic forces, stress, and magnetic forces,
\begin{equation}\label{eq:training:loss}
    \mathcal L =
    w_E\mathcal L_E + w_F\mathcal L_F
    + w_S\mathcal L_S + w_G\mathcal L_G .
\end{equation}
Here $\mathcal L_E$ is the mean loss in energy per atom over the structures in a minibatch.
The losses $\mathcal L_F$, $\mathcal L_S$, and $\mathcal L_G$ are averages over the components of $\mathbf F_i$, $\mathbf S$, and $\mathbf G_i$, respectively, in the minibatch.
If a reference quantity is unavailable, its weight is zero.
We use the mean squared error for \ce{FeAl}, \ce{CrN}, and \ce{FePd} and the Huber loss~\cite{huber1964robust} for \ce{Fe} and MatPES.
The energy scale $\sigma$ in \eref{eq:total:energy} is set to the root mean square of the atomic force components in the training set~\cite{chen2025atomistic}.
The one-body reference $E_{0,z^i}(m^i)$ is fitted to the total energies of the training configurations by linear least squares.
Both quantities are held fixed during optimization.
The network weights are optimized using AdamW with a cosine learning-rate schedule, and an exponential moving average of the weights is used for evaluation.
We select the model with the lowest validation error and report its performance on the held-out test set.
Supplementary Table~S2 lists the training hyperparameters for each dataset.

For pretraining on the MatPES dataset with magnetic moments, we use the Bader moments as inputs to \model{}.
Finetuning on Fe starts from the pretrained weights and updates all network parameters using only the Fe training data.
The atomic magnetic moments are taken from the Fe dataset, while $\sigma$, $m_0$, and $m_{\max}$ retain their pretrained values.
To align the MatPES and Fe energy references, we adjust the constant term of the one-body reference $E_{0,\mathrm{Fe}}(m)$ in \eref{eq:total:energy} by a least-squares fit to the total energy residuals on the Fe training set (supplementary Sec.~S5).
For pretraining without using magnetic moments, we set all atomic magnetic moments to zero and $m_0=m_{\max}=1~\mu_B$.
Before finetuning, $m_0$ and $m_{\max}$ are replaced with values determined from the Fe training data, while $\sigma$ retains its pretrained value.
The remaining finetuning procedure is identical to that described above.

For the bcc--hcp transformation, each finetuning iteration starts from the same parent Fe potential trained from scratch on the full Fe training set.
We adopt a multihead replay finetuning strategy~\cite{chaudhry2019tiny} to mitigate catastrophic forgetting, whereby finetuning on a small set of additional configurations can degrade the accuracy of the potential in previously learned regions of the energy landscape.
Two energy prediction heads share a common representation of the local atomic and magnetic environments.
One head is trained on the additional DFT configurations accumulated over successive iterations and the other on configurations sampled from the original Fe training set.
The head trained on the additional DFT configurations is used for the structural transformation studies.
Further details of the DFT calculations, data selection, and finetuning protocol are provided in supplementary Sec.~S7.

\subsection{Phonon calculations}
\label{sec:methods:vibrations}

We calculate the phonon dispersions of \ce{CrN} using the finite-difference method implemented in Phonopy~\cite{togo2023implementation,togo2023first}.
The FM, AFM, and PM calculations use the same $2\times2\times2$ conventional rocksalt supercell with a lattice parameter of $4.15~\text{\AA}$.
In all three states, the Cr moment directions remain fixed and the N moments are held at zero.
For each displacement of $\pm0.005~\text{\AA}$, the Cr moment magnitudes are relaxed independently from their equilibrium values in the undisplaced supercell.
The PM state is represented by 50 random arrangements, each with equal numbers of up and down Cr moments~\cite{kotykhov2025actively}.
For each displacement pair, the PM force constants are obtained from the force differences averaged over these arrangements.
We also include a nonanalytic correction to the dynamical matrix to capture the LO--TO splitting near $\Gamma$ (supplementary Sec.~S3).

For disordered \ce{Fe22Pd10}, we perform $NVT$ molecular dynamics simulations at $300~\mathrm K$ using the Atomic Simulation Environment (ASE)~\cite{larsen2017atomic}.
The simulations use an 864-atom supercell, a Nos\'e--Hoover thermostat, and a time step of $1~\mathrm{fs}$.
Before each time step, the Fe and Pd moment magnitudes are relaxed while preserving their FM alignment.
Summing the mass-weighted velocity power spectra of the Fe atoms gives the Fe-partial vibrational density of states~\cite{dove1993introduction},
\begin{equation} \label{eq:phonon:dos}
    g_{\mathrm{Fe}}(\omega) \propto
    \sum_{i\in\mathrm{Fe}} M_i
    \left\lVert
        \sum_k w_k\mathbf v_i(t_k)\exp(\mathrm i\omega t_k)
    \right\rVert^2 ,
\end{equation}
where $M_i$ is the mass of atom $i$, $\mathbf v_i(t_k)$ is its velocity at time $t_k$, and $\omega$ is the angular frequency.
For $N_t$ velocity samples recorded at intervals $\Delta t$, $t_k=k\Delta t$ and $w_k=1-[2k/(N_t-1)-1]^2$ is the Welch window weight, with $k=0,\ldots,N_t-1$.
To reduce fluctuations arising from finite sampling, each spectrum is convolved with a Gaussian kernel of standard deviation $0.4~\mathrm{meV}$ and then normalized to unit area over 0--$60~\mathrm{meV}$.

\subsection{Frozen magnon method}
\label{sec:methods:magnon}

We construct conical spin spirals in a $1\times1\times64$ supercell of conventional bcc Fe with a lattice parameter of $a=2.83~\text{\AA}$.
The wave vector $\mathbf q$ is commensurate with the supercell and lies along $[001]$.
Each moment makes an angle $\theta$ with the cone axis, which lies along $[001]$, $[101]$, or $[100]$.
The magnetic moments within each (001) atomic layer are parallel, and their azimuthal angle about the cone axis advances by $|\mathbf q|a/2$ between successive layers.
The moment magnitude is fixed at $m=2.193~\mu_B$, the equilibrium value of FM bcc Fe predicted by \model{}.

For each cone axis, \model{} predicts the energy per atom $E(\mathbf q,\theta)$ of the spin spiral.
The reference energy $E(\mathbf 0,\theta)$ corresponds to a uniform FM state with all moments tilted by the same angle $\theta$ from the cone axis.
With $\Delta E(\mathbf q,\theta)=E(\mathbf q,\theta)-E(\mathbf 0,\theta)$, the small-angle approximation gives the magnon energy~\cite{sipr2020assessing}
\begin{equation}  \label{eq:fe:magnon}
    \hbar\omega(\mathbf q) \approx \frac{4\,\Delta E(\mathbf q, \theta)}{m \sin^2\theta},
\end{equation}
where $m$ is expressed in units of $\mu_B$.
We fix the cone angle at $\theta=10^\circ$ to balance the accuracy of the small-angle approximation against the numerical precision of the energy differences.

\subsection{Monte Carlo simulations}
\label{sec:methods:curie}

All simulations start from ferromagnetic bcc Fe in a supercell of $8\times8\times8$ conventional unit cells ($N=1024$ atoms, $a=2.83~\text{\AA}$).
In fixed-lattice MC simulations, the atoms remain at their ideal lattice sites.
Each MC sweep consists of $N$ single-site Metropolis trial moves.
The magnetic moments are free to rotate, and their magnitudes either fluctuate or remain fixed at $2.193~\mu_B$, the equilibrium moment of ferromagnetic bcc Fe predicted by \model{}.
In MDMC simulations, each MC sweep is preceded by 100 molecular dynamics (MD) steps.
During these MD steps, the magnetic moments are held fixed, and the atomic positions evolve in the $NVT$ ensemble using a Langevin thermostat with a friction coefficient of $0.01~\mathrm{fs}^{-1}$.
The MD time step is $1~\mathrm{fs}$.

The magnetization per atom is $m(T)=\langle|\sum_i\mathbf m^i|\rangle/N$, where $\langle\cdot\rangle$ denotes an ensemble average.
Following Ref.~\cite{kouvel1968magnetic}, we determine $T_C$ by fitting the magnetization in the ordered phase to the critical power law $m(T)=A(1-T/T_C)^\beta$, with $A$, $T_C$, and $\beta$ as free parameters.
The temperature at which the magnetic susceptibility peaks serves as both the upper bound of the fitting range and a consistency check on the fitted $T_C$ (supplementary Sec.~S6).

\section*{Data availability}

We used the publicly available datasets for \ce{FePd}~\cite{burov2027active}, \ce{FeAl}~\cite{kotykhov2023constrained}, \ce{CrN}~\cite{kotykhov2025actively}, and \ce{Fe}~\cite{rinaldi2024non}, along with version 2025.2 of MatPES~\cite{kaplan2025foundational}.
The pretrained \model{} models are available at \url{https://github.com/wengroup/carnet_run}.

\section*{Code availability}

The \model{} source code is available at \url{https://github.com/mjwen/carnet}.

\section*{Acknowledgements}

This work was supported by the Fundamental and Interdisciplinary Disciplines Breakthrough Plan of the Ministry of Education of China (JYB2025XDXM102).
Computational resources were provided by the Center for HPC at the University of Electronic Science and Technology of China and the Hefei Advanced Computing Center.

\section*{Author contributions}

M.Z.: formal analysis, visualization, and writing -- review \& editing;
Y.Z.: formal analysis and writing -- review \& editing;
Q.C.: writing -- review \& editing;
L.D.: supervision and writing -- review \& editing;
M.W.: conceptualization, methodology, software, formal analysis, visualization, supervision, writing -- original draft, and writing -- review \& editing.

\section*{Competing interests}

The authors declare no competing interests.

\def\bibsection{\section*{\refname}}

\input{main.bbl}

\end{document}


\title{\Large Supplementary Information:\texorpdfstring{\\[0.4em]}{ }\manuscripttitle}

\author{Mingxiang Zhang}
\thanks{These authors contributed equally to this work.}
\affiliation{Institute of Fundamental and Frontier Sciences, University of Electronic Science and Technology of China, Chengdu, China}
\author{Yang Zhou}
\thanks{These authors contributed equally to this work.}
\affiliation{National Engineering Research Center of Electromagnetic Radiation Control Materials, University of Electronic Science and Technology of China, Chengdu, China}
\affiliation{Key Laboratory of Multi Spectral Absorbing Materials and Structures of Ministry of Education, University of Electronic Science and Technology of China, Chengdu, China}
\author{Qun~Chen}
\affiliation{Institute of Fundamental and Frontier Sciences, University of Electronic Science and Technology of China, Chengdu, China}
\author{Longjiang Deng}
\affiliation{National Engineering Research Center of Electromagnetic Radiation Control Materials, University of Electronic Science and Technology of China, Chengdu, China}
\affiliation{Key Laboratory of Multi Spectral Absorbing Materials and Structures of Ministry of Education, University of Electronic Science and Technology of China, Chengdu, China}
\author{Mingjian Wen}
\email{mjwen@uestc.edu.cn}
\affiliation{Institute of Fundamental and Frontier Sciences, University of Electronic Science and Technology of China, Chengdu, China}

\maketitle
\clearpage

\setcounter{tocdepth}{2}
\begingroup
\hypersetup{linktoc=all,linkcolor=NavyBlue}
\tableofcontents
\endgroup
\clearpage
\raggedbottom

\section{Model architecture and training hyperparameters}
\label{sec:si:training}

\begin{table}[H]
\centering
\caption{\textbf{Model architectures for \model{}.}
The moment scale $m_0$ is the root mean square of the moment magnitudes over all atoms in the training set.
For MatPES, we determine the upper bound separately for each species $z$ as $m_{\max}^{(z)}=1.1\max_{i:z^i=z}m^i+0.1\,\mu_B$.
}
\label{tab:si:training}
\begin{tabular}{@{\extracolsep{0.35em}}lrrrrrr@{}}
\hline
 & FeAl & CrN & FePd & Fe & MatPES-PBE & MatPES-r2SCAN \\
\hline
Message-passing layers $N_{\mathrm{layer}}$ & 3 & 2 & 2 & 2 & 2 & 2 \\
Feature channels $N_u$ & 64 & 64 & 48 & 64 & 128 & 128 \\
Max. tensor rank $l_{\max}$ & 3 & 2 & 2 & 2 & 2 & 2 \\
Max. hyper moment degree $\nu_{\max}$ & 3 & 3 & 3 & 3 & 3 & 3 \\
\hline
Neighbor cutoff $r_{\mathrm{cut}}$ (\AA) & 5 & 5 & 5 & 5 & 6 & 6 \\
Moment scale $m_0$ ($\mu_B$) & 1.729 & 1.852 & 2.266 & 2.030 & 1.041 & 1.143 \\
Moment upper bound $m_{\max}$ ($\mu_B$) & 3.8 & 3.2 & 4.32 & 4.392 & per species & per species \\
Chebyshev degree for $r$, $N_\beta$ & 8 & 8 & 8 & 8 & 8 & 8 \\
Chebyshev degree for $m$, $N_\beta^{m}$ & 8 & 8 & 8 & 8 & 8 & 8 \\
One-body degree $N_0$ & 0 & 0 & 2 & 0 & 1 & 1 \\
\hline
\end{tabular}
\end{table}

\begin{table}[H]
\centering
\caption{\textbf{Training hyperparameters for \model{}.}
Loss weights follow the order $(w_E,w_F,w_S,w_G)$ in main Eq.~(16).
The Huber thresholds are in eV/atom for energy, eV/\AA{} for forces, and eV/\AA$^3$ for stress.
The exponential moving average decay is 0.999.}
\label{tab:si:optimization}
\begin{tabular}{@{\extracolsep{0.35em}}lcccccc@{}}
\hline
 & FeAl & CrN & FePd & Fe & MatPES-PBE & MatPES-r2SCAN \\
\hline
Structures per batch & 2 & 8 & 8 & -- & -- & -- \\
Max. edges per batch & -- & -- & -- & 40000 & 45000 & 45000 \\
\hline
Loss & MSE & MSE & MSE & Huber & Huber & Huber \\
Huber threshold & -- & -- & -- & 0.01 & 0.01 & 0.01 \\
Loss weights & 1,1,1,1 & 1,1,1,1 & 1,1,10,0 & 1,1,0,0 & 1,1,10,0 & 1,1,10,0 \\
\hline
Initial learning rate & $2{\times}10^{-4}$ & $2{\times}10^{-4}$ & $2{\times}10^{-4}$ & $2{\times}10^{-4}$ & $5{\times}10^{-4}$ & $5{\times}10^{-4}$ \\
Final learning rate & $10^{-6}$ & $10^{-6}$ & $10^{-6}$ & $10^{-6}$ & $10^{-5}$ & $10^{-5}$ \\
Max. epochs & 1000 & 1000 & 1000 & 1000 & 100 & 100 \\
\hline
Validation quantity & $G$ & $F$ & $F$ & $F$ & $F$ & $F$ \\
Validation metric & RMSE & RMSE & RMSE & MAE & MAE & MAE \\
\hline
\end{tabular}
\end{table}

\section{One-body energy reference}
\label{sec:si:onebody}

For species $z$ and moment magnitude $m$, the one-body reference in main Eq.~(14) is
\begin{equation} \label{eq:onebody}
    E_{0,z}(m)=\sum_{n=0}^{N_0} W_{zn} T_n\!\left(x_z(m)\right),
    \qquad
    x_z(m)=\min\!\left\{\left(\frac{m}{m_{\max}^{(z)}}\right)^2,1\right\}.
\end{equation}
Here $T_n$ is the Chebyshev polynomial of the first kind of degree $n$, $N_0$ is the maximum polynomial degree, and $m_{\max}^{(z)}$ is the upper bound of the magnetic radial expansion, which can be shared across all species or chosen separately for each species.
The dependence on $m^2$ ensures that the one-body magnetic force vanishes continuously at zero moment.
For $N_0=0$, the reference reduces to a constant for each species.
We fit the coefficients $W_{zn}$ by linear least squares to reproduce the total energy of each training configuration as a sum of one-body contributions.

\section{Electrostatic correction for paramagnetic CrN}
\label{sec:si:vibrations}

In PM \ce{CrN}, long-range dipole--dipole interactions give rise to LO--TO splitting near $\Gamma$.
For isotropic Born effective charges and dielectric permittivity, the nonanalytic contribution to the dynamical matrix in the long-wavelength limit takes the form~\cite{togo2023implementation}
\begin{equation} \label{eq:si:crn:nac}
    D^{\mathrm{NA}}_{i\alpha,j\beta}(\mathbf q)
    \propto
    \frac{Z_i^*Z_j^*}{\epsilon_\infty\sqrt{M_iM_j}}
    \frac{q_\alpha q_\beta}{|\mathbf q|^2}.
\end{equation}
The last factor depends on the direction along which the wave vector $\mathbf q$ approaches zero, making this contribution nonanalytic at $\Gamma$.
Finite-range interatomic potentials such as \model{} cannot directly capture this contribution because the Fourier transform of finite-range force constants is analytic in $\mathbf q$.
We therefore include the nonanalytic correction using Phonopy~\cite{togo2023implementation}, with $Z_{\mathrm{Cr}}^*=+4.4e$, $Z_{\mathrm{N}}^*=-4.4e$, and $\epsilon_\infty=22$, following Kotykhov et al.~\cite{kotykhov2025actively}.

\begin{figure}[H]
    \centering
    \includegraphics[width=0.8\textwidth]{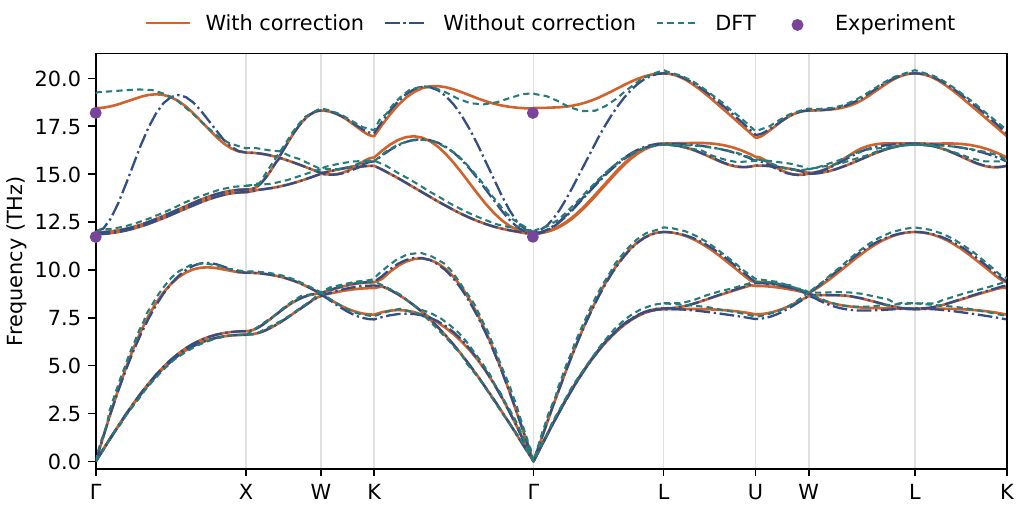}
    \caption{\textbf{Effect of the electrostatic correction on the phonon dispersion of PM \ce{CrN}.}
    The DFT dispersion and experimental frequencies at $\Gamma$ are the same as in main Fig.~2a.}
    \label{fig:si:crn:nac}
\end{figure}

\fref{fig:si:crn:nac} compares the dispersions calculated from the same force constants with and without the correction.
Near $\Gamma$, the correction raises the longitudinal optical frequency, improving agreement with DFT and experiment, while the two transverse optical frequencies remain nearly unchanged.
Away from $\Gamma$, the corrected and uncorrected dispersions largely overlap.

\section{Energy and force errors on MatPES PBE}
\label{sec:si:matpes}

\begin{figure}[H]
    \centering
    \includegraphics[width=0.96\textwidth]{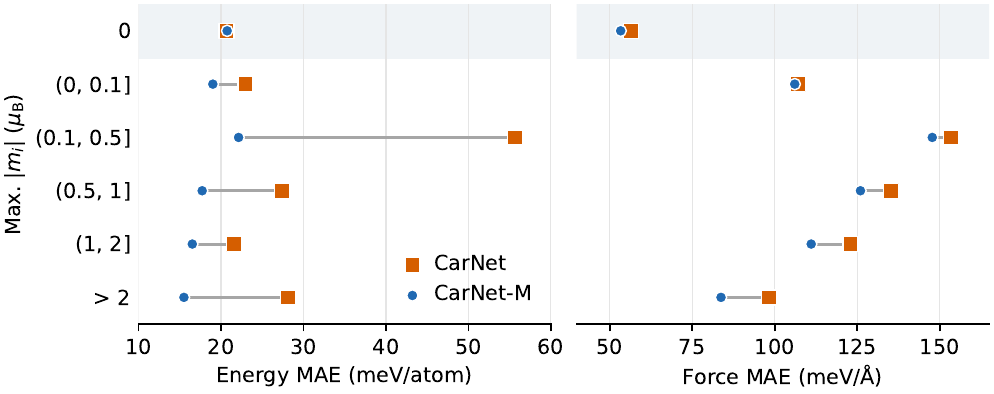}
    \caption{\textbf{Energy and force MAEs on MatPES PBE as a function of magnetic moment magnitude.}}
    \label{fig:si:matpes:moment}
\end{figure}

For each structure in the MatPES PBE test set, we determine the largest absolute Bader moment among its atoms, $\max_i|m_i|$.
We use the maximum rather than the mean moment magnitude because a structure may contain atoms with large magnetic moments even when most of its atoms are nonmagnetic.
\fref{fig:si:matpes:moment} compares the energy and force MAEs of CarNet and \model{} for structures grouped by $\max_i|m_i|$.

The largest reduction in energy MAE from CarNet to \model{} occurs for $0.1<\max_i|m_i|\leq 0.5~\mu_B$.
CarNet underestimates the energy by more than $200~\mathrm{meV/atom}$ for 88 of the 1620 structures in this group.
These 88 structures account for $88\%$ of the reduction in energy MAE within the group, and 74 of them contain lanthanides or actinides.

\section{Transfer learning on Fe}
\label{sec:si:fe:fixedgeometry}

\subsection{Training protocol and energy alignment}

We pretrain two \model{} potentials on the same MatPES PBE configurations, one with Bader moments and the other with all moments set to zero.
For each training set size (200, 800, 3200, or 12800 Fe configurations), we perform three independent runs (main Fig.~3a and b).
Within each run, the same Fe configurations and magnetic moments are used to finetune both pretrained potentials and train a third from scratch.
All three potentials use the MatPES-PBE architecture in \tref{tab:si:training} and are trained for 200 epochs on Fe.

Before finetuning, we align the energy reference of each pretrained potential with that of the Fe dataset by shifting the constant term $W_{\mathrm{Fe},0}$ in \eref{eq:onebody}.
For a configuration $c$ with $N_c$ atoms, let $r_c=E_c^{\mathrm{ref}}-E_c^{\mathrm{pre}}$ denote the difference between the reference and pretrained total energies.
Minimizing the sum of squared residuals $(r_c-N_c\Delta)^2$ over the full Fe training set gives the shift per atom
\begin{equation} \label{eq:energy:offset}
    \Delta = \frac{\sum_c N_c r_c}{\sum_c N_c^2},
    \qquad W_{\mathrm{Fe},0}\leftarrow W_{\mathrm{Fe},0}+\Delta .
\end{equation}
The shifts are $-0.0364~\mathrm{eV/atom}$ for pretraining without moments and $+0.4740~\mathrm{eV/atom}$ for pretraining with moments.
They leave forces and energy differences at fixed composition unchanged.

\subsection{Magnetic states at fixed geometry}

For the fixed-geometry comparison in \tref{tab:si:fe:fixedgeometry}, we select periodic configurations from the Fe test set, excluding defect structures and magnetic states used for training.
Magnetic states related by a change of origin or global time reversal count as a single state.
Forming all distinct pairs of magnetic states at each of the 849 geometries yields 6039 pairs from 2777 configurations.

Changes in magnetic order can alter the energy without changing the atomic forces.
In highly symmetric crystals, for example, the atomic forces can vanish by symmetry in both magnetic states even when their energies differ.
We therefore restrict the force comparison to pairs for which the DFT forces differ on at least one atom, leaving 531 pairs at 189 geometries.
The absolute errors in force changes are averaged over atoms and Cartesian components.
For both energies and forces, we first average the absolute errors over pairs at each geometry and then weight the contributing geometries equally.

\begin{table}[H]
    \centering
    \caption{\textbf{Mean absolute errors in energy and force changes between magnetic states of Fe at fixed geometry.}
    All three models are trained on 800 Fe configurations.
    Values are averaged over three independent runs, with standard deviations in parentheses.}
    \label{tab:si:fe:fixedgeometry}
    \begin{tabular}{@{\extracolsep{1em}}lrr@{}}
    \hline
    Training procedure & $\Delta E$ (meV/atom) & $\Delta F$ (meV/\AA) \\
    \hline
    Trained from scratch & 84.8 (6.0) & 117.9 (4.6) \\
    Pretrained without moments & 19.1 (0.6) & 50.7 (2.9) \\
    Pretrained with moments & 16.7 (0.1) & 47.4 (2.2) \\
    \hline
    \end{tabular}
\end{table}

\section{Curie temperature of bcc Fe}
\label{sec:si:fe:curie}

\subsection{Sampling and estimation of the Curie temperature}

With fixed moment magnitudes, all Monte Carlo (MC) trial moves are rotations.
With longitudinal spin fluctuations (LSF), half of the trial moves are rotations and half change the magnitude of a single moment.
For rotations, the width of the Gaussian proposal distribution is adjusted during equilibration to achieve an acceptance rate of $50\%$ and held fixed thereafter.
Proposed changes in magnitude are drawn uniformly from $[-0.5,0.5]~\mu_B$, with the resulting magnitudes reflected at 0 and $3.8~\mu_B$.
At each temperature, equilibration takes 500--1000 MC sweeps or coupled molecular dynamics and Monte Carlo (MDMC) cycles, followed by 1500--5000 sweeps or cycles for measurement.

\begin{figure}[H]
    \centering
    \includegraphics[width=\textwidth]{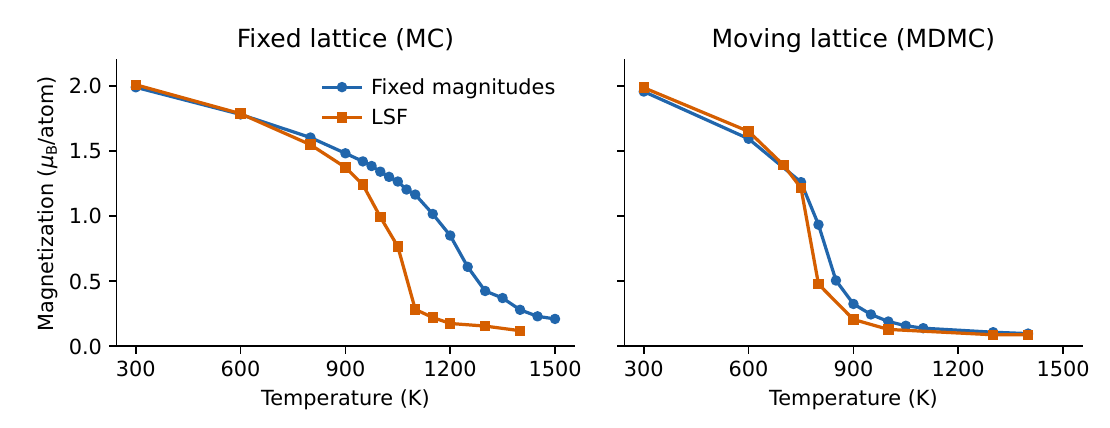}
    \caption{\textbf{Magnetization of bcc Fe with and without longitudinal spin fluctuations.}}
    \label{fig:si:fe:curie:controls}
\end{figure}

\begin{figure}[H]
    \centering
    \includegraphics[width=\textwidth]{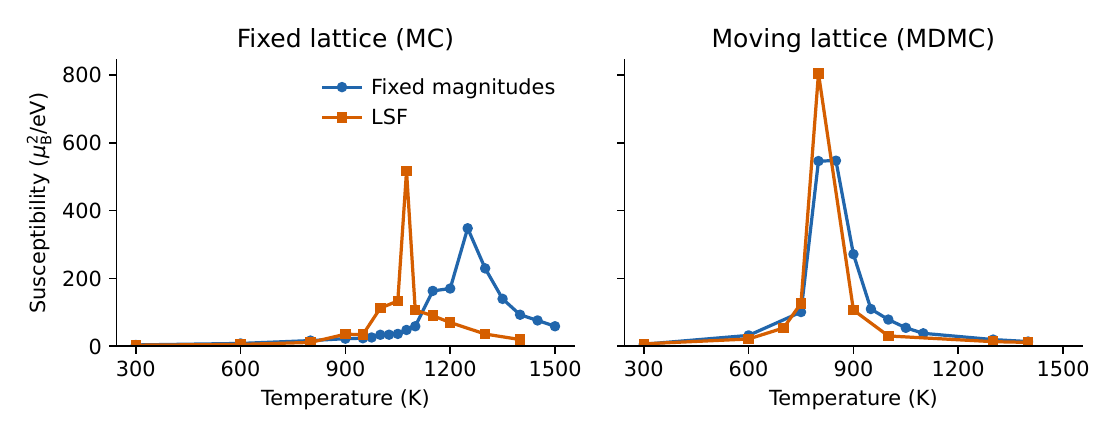}
    \caption{\textbf{Magnetic susceptibility of bcc Fe with and without longitudinal spin fluctuations.}}
    \label{fig:si:fe:curie:chi}
\end{figure}

We estimate the Curie temperature $T_C$ by fitting the magnetization per atom in the ordered phase to the critical power law $m(T)=A(1-T/T_C)^\beta$.
As a consistency check, we also estimate $T_C$ from the peak in the magnetic susceptibility, which arises from enhanced magnetization fluctuations near the ferromagnetic transition.
With $\mathbf M=\sum_i\mathbf m^i$ denoting the total magnetic moment of the $N$ atoms and $\langle\cdot\rangle$ an ensemble average, the susceptibility per atom is~\cite{holm1993finite}
\begin{equation} \label{eq:susceptibility}
    \chi(T) =
    \frac{
        \langle |\mathbf M|^2 \rangle - \langle |\mathbf M| \rangle^2
    }{
        k_B T N
    },
\end{equation}
where $k_B$ is the Boltzmann constant.
The two estimates of $T_C$ agree within $20~\mathrm K$ (\fref{fig:si:fe:curie:controls} and \fref{fig:si:fe:curie:chi}).

\subsection{Energy cost of reversing one magnetic moment}
\label{sec:si:reversal}

To assess how thermal atomic motion affects the stability of ferromagnetic order, we calculate the energy cost of reversing a single magnetic moment in a supercell of $8\times8\times8$ conventional bcc Fe unit cells ($N=1024$ atoms, $a=2.83~\text{\AA}$).
Starting from a ferromagnetic configuration with all moment magnitudes fixed at $2.193~\mu_B$, we reverse one moment by $180^\circ$ while keeping the atomic positions and all other moments fixed.
The increase in total energy gives the energy cost of reversal.

We perform this calculation for both the ideal bcc lattice and thermally displaced structures extracted from the final frames of the fixed-magnitude MDMC trajectories.
The root-mean-square atomic displacements in these structures range from 0.26 to $0.30~\text{\AA}$.
The energy cost of reversal decreases from $820~\mathrm{meV}$ on the ideal lattice to $503$--$520~\mathrm{meV}$ on the thermally displaced lattices, a reduction of approximately $37\%$.

\section{Structural transformations in iron}
\label{sec:si:fe:refinement}

\subsection{Structural pathways and phase stability}
\label{sec:si:fe:reference}

The Bain path in main Fig.~6d has a fixed volume of $11.3326~\text{\AA}^3/\mathrm{atom}$, whereas the published Fe dataset~\cite{rinaldi2024non} spans multiple volumes.
At each available $c/a$, we interpolate the NM energies linearly in volume.
For FM and AFM Fe, we interpolate the energies in volume and moment magnitude, then minimize over the magnitude at the fixed volume.
Linear interpolation in $c/a$ gives the DFT energies at the 13 plotted ratios.

For the bcc--hcp transition pressure and the Burgers path, we perform collinear DFT calculations in VASP~6.5.1~\cite{kresse1996efficient} with PBE~\cite{perdew1996generalized} and the standard Fe PAW potential~\cite{blochl1994projector,kresse1999ultrasoft}.
The plane-wave cutoff is $500~\mathrm{eV}$, the electronic convergence threshold is $10^{-6}~\mathrm{eV}$, and the first-order Methfessel--Paxton smearing width is $0.2~\mathrm{eV}$.
The $\Gamma$-centered $k$-point meshes have a target spacing of $0.18~\text{\AA}^{-1}$ and remain fixed at $9\times15\times9$ along the Burgers path.

To determine the transition pressure (main Fig.~6e), we calculate the energies of FM bcc Fe and AFM-II hcp Fe at nine volumes each.
At each volume, DFT relaxations of the hcp cell shape and atomic positions use a force threshold of $0.005~\mathrm{eV}/\text{\AA}$.
For \model{}, we relax the common moment magnitude on the same structures.
We fit each energy--volume curve to the Birch--Murnaghan equation of state and minimize $E(V)+PV$ over volume to locate the enthalpy crossing.

To compute the enthalpy profiles along the Burgers path (main Fig.~6f), we follow the shear-and-shuffle construction of Johnson and Carter~\cite{johnson2008nonadiabaticity}.
The path connects bcc and hcp Fe at their equilibrium volumes near the DFT transition pressure, 10.829 and $10.073~\text{\AA}^3/\mathrm{atom}$, respectively.
We sample 17 equally spaced points along the path from bcc ($\lambda=0$) to hcp ($\lambda=1$).
During shear ($0\leq\lambda\leq0.5$), the cell vectors vary linearly at fixed fractional coordinates.
During shuffle ($0.5\leq\lambda\leq1$), the fractional coordinates vary linearly at fixed cell vectors.
At each point, the atomic structure is held fixed while the magnetic moments relax from the FM, NM, AFM-I, and AFM-II initial states.
At the DFT transition pressure of $10.14~\mathrm{GPa}$, we evaluate $E+PV$ at each prescribed volume relative to the enthalpy of FM bcc Fe calculated with the same method.

\subsection{Data selection and finetuning}

For Iteration~1, we generate 43 bcc and hcp Fe configurations at volumes intermediate between those used to determine the transition pressure.
For hcp Fe, we also apply small strains or atomic displacements.
Both phases are sampled in the FM, NM, AFM-I, and AFM-II states.
For the FM and AFM states, we sample several moment magnitudes using a penalty functional in VASP to constrain the magnitudes and directions of the local magnetic moments.

In Iterations~2 and 3, errors along the Burgers path guide the choice of magnetic states and regions to sample.
We vary shear and shuffle independently to generate structures off the path.
We select structures whose distance from the path is comparable to the spacing between neighboring structures along it.
We represent each structure by its normalized, atom-averaged smooth overlap of atomic positions (SOAP) power spectrum~\cite{bartok2013representing}.
Let $d_{\mathrm{step}}$ denote the median Euclidean distance between the SOAP vectors of consecutive path structures.
The distance from each selected structure to the nearest path structure lies between $0.7d_{\mathrm{step}}$ and $1.3d_{\mathrm{step}}$.

In Iteration~2, we select four structures near the shear stage and four near the shuffle stage.
Evaluating each in the NM and AFM-I states gives 16 configurations.
In Iteration~3, we select two structures near the end of shear for AFM-I and two near $\lambda=0.69$ for FM.
Three moment magnitudes per structure give 12 additional configurations, bringing the total to 71.
Neither the volume scans used to determine the transition pressure nor the structures along the Burgers path were included in finetuning.

Each iteration starts from the same parent Fe potential and uses all additional configurations accumulated up to that iteration.
We fit a constant shift per Fe atom to the differences between the energies predicted by the parent potential and the additional DFT energies.
Each epoch of multihead replay finetuning mixes the additional configurations with samples from the original Fe training set in a 5:95 ratio.
Finetuning runs for 100 epochs with a cosine learning-rate schedule.
We select the checkpoint with the lowest force MAE on the original Fe validation set, evaluated using the corresponding prediction head.

\section{Inference benchmark}
\label{sec:si:inference}

We benchmark three \model{} models trained on MatPES-r2SCAN with one, two, and three message-passing layers.
All other model hyperparameters are the same as those of the MatPES-r2SCAN model in \tref{tab:si:training}.
The three models contain 701313, 1496962, and 2370947 parameters, respectively.

The benchmark uses periodic bcc Fe supercells of increasing size with a lattice parameter of $2.83~\text{\AA}$.
Each atom is assigned a magnetic moment of $2.2~\mu_B$ with its direction sampled independently and uniformly on the unit sphere.
All calculations use single precision on one NVIDIA RTX~5090 GPU with 32~GB of memory.
For each model, we use bisection to locate the GPU memory limit.
The search stops when the largest supercell that fits in memory and the smallest that exceeds it differ by 1024 atoms.

The timings include the evaluation of energy, atomic forces, and magnetic forces.
The neighbor list (64 neighbors per atom) remains on the GPU, so the timings exclude its construction and transfer.
After five warmup evaluations, we average the inference time over 3--20 consecutive evaluations, using more repetitions for smaller systems to reduce timing fluctuations.
The GPU is synchronized before and after timing.
For each model, the reported time is the mean of three independent runs.
The benchmark for the original nonmagnetic CarNet uses the same Fe supercells, cutoff, and timing protocol.

\section{Sensitivity to magnetic moment assignment}
\label{sec:si:partitioning}

The MatPES benchmarks in main Table~II use all configurations with available Bader moments.
To compare Bader~\cite{bader1991quantum} and DDEC6~\cite{gabaldonlimas2016introducing} moments on the same configurations, we retain only structures with both assignments in each training, validation, and test split.
For each dataset, both models in \tref{tab:si:partitioning} use these common splits and the same training protocol.
The Bader models are therefore trained and evaluated on smaller sets, so their MAEs differ slightly from those in main Table~II.

\begin{figure}[H]
    \centering
    \includegraphics[width=\textwidth]{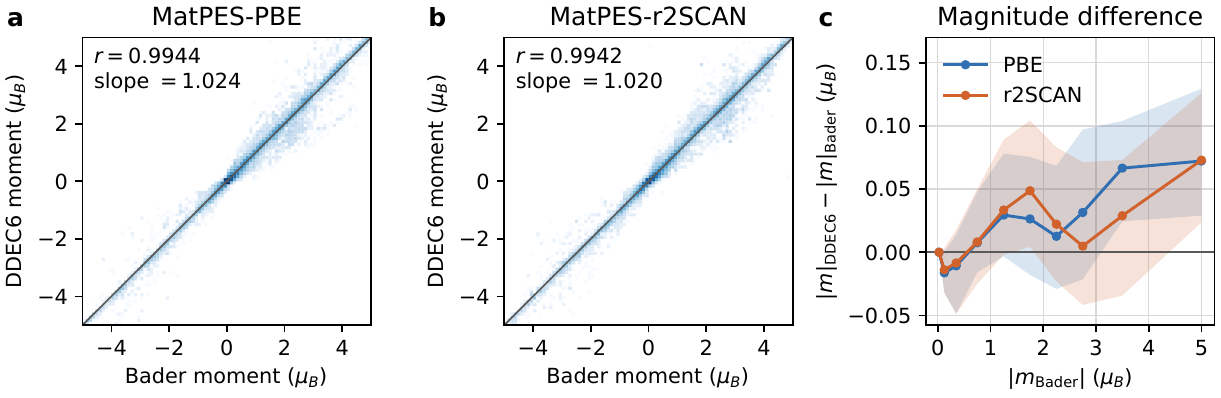}
    \caption{\textbf{Bader and DDEC6 moments on the MatPES test sets.}
    \textbf{a, b} Signed atomic moments for PBE and r2SCAN on a logarithmic density scale.
    The diagonal denotes equality.
    The annotations give the Pearson correlation coefficient $r$ and the slope of a linear fit.
    \textbf{c} Lines and shading show the median and interquartile range of $|m_{\mathrm{DDEC6}}|-|m_{\mathrm{Bader}}|$ in bins of $|m_{\mathrm{Bader}}|$.}
    \label{fig:si:partitioning}
\end{figure}

On both MatPES test sets, the signed Bader and DDEC6 atomic moments have a Pearson correlation of 0.994 (\fref{fig:si:partitioning}a and b).
\fref{fig:si:partitioning}c shows how the difference in moment magnitude varies with $|m_{\mathrm{Bader}}|$.
For atoms with $|m_{\mathrm{Bader}}|>0.5~\mu_B$, the mean moment magnitude is larger for DDEC6 by $1.9\%$ for PBE and $1.8\%$ for r2SCAN.

\begin{table}[H]
    \centering
    \caption{\textbf{Test MAEs of \model{} with Bader or DDEC6 moments.}}
    \label{tab:si:partitioning}
    \begin{tabular}{@{\extracolsep{0.75em}}llrrr@{}}
        \hline
        Dataset & Moments & $E$ (meV/atom) & $\mathbf F$ (meV/\AA) & $\mathbf S$ (GPa) \\
        \hline
        MatPES--PBE    & Bader   & 18.3 & 104.7     & 0.557 \\
                       & DDEC6   & 18.5 & 105.2     & 0.560 \\
        \hline
        MatPES--r2SCAN & Bader   & 23.6 & 135.5     & 0.673 \\
                       & DDEC6   & 23.6 & 134.1     & 0.664 \\
        \hline
    \end{tabular}
\end{table}

\def\bibsection{\section*{\refname}} 

\bibliography{si}

%% file: main.bbl
%